%% file: main_arxiv.tex
\documentclass[11pt]{article}

\usepackage[margin=1in]{geometry}
\usepackage{amsmath, amssymb, amsthm}
\usepackage{newtxtext, newtxmath}
\usepackage{graphicx}
\usepackage{booktabs}   
\usepackage{authblk}    
\usepackage{algorithm}
\usepackage{algpseudocode}
\usepackage{tikz}
\usepackage{tcolorbox}
\usepackage{mathtools}
\usepackage{bm}
\usepackage{hyperref}
\usepackage{cleveref}

\newtheorem{theorem}{Theorem}
\Crefname{theorem}{Theorem}{Theorems}
\newtheorem{lemma}{Lemma}
\Crefname{lemma}{Lemma}{Lemmas}
\newtheorem{definition}{Definition}
\Crefname{definition}{Definition}{Definitions}
\newtheorem{corollary}{Corollary}
\Crefname{corollary}{Corollary}{Corollaries}
\newtheorem{example}{Example}
\Crefname{example}{Example}{Examples}

\DeclareMathOperator*{\argmax}{arg\,max}
\DeclareMathOperator*{\argmin}{arg\,min}

\makeatletter
\@ifclassloaded{informs4}{}{%
  \let\amsthmproof\proof
  \let\endamsthmproof\endproof
  \renewenvironment{proof}[1]{%
    \amsthmproof[{#1}]%
  }{%
    \endamsthmproof
  }%
}
\makeatother

\usepackage{natbib}

\usepackage{hyperref}

\input{header}

\title{
    Majorization Minimax Optimality: A New Analysis Paradigm for Online Resource Allocation\thanks{
        Our work is a closely related follow-up to \cite{banerjee2026water}.
        We subsume most of their results, provide generalizations, and streamline analysis.
        See \Cref{subsec:intro:related_work} for more details.
        This research was supported by Air Force Office of Scientific Research (AFOSR) Grant FA9550-231-0068, National Science Foundation (NSF) Grants ECCS-1847393, CNS-1955997, CCF2402851, and a Cornell Duffield Engineering SPROUT Award.
    }
}

\author[1]{Siddhartha Banerjee\thanks{\href{mailto:sbanerjee@cornell.edu}{\texttt{sbanerjee@cornell.edu}}}}
\author[1]{Ramiro N. Deo-Campo Vuong\thanks{\href{mailto:ramdcv@cs.cornell.edu}{\texttt{ramdcv@cs.cornell.edu}}}}
\author[1]{Robert Kleinberg\thanks{\href{mailto:rdk@cs.cornell.edu}{\texttt{rdk@cs.cornell.edu}}}}

\affil[1]{Cornell University}

\date{} 

\begin{document}

\maketitle

\begin{abstract}
    Online equitable allocation of divisible resources to agents is a fundamental problem.
    We consider when feasible allocations are bases of a \emph{polymatroid}, which models operational constraints found in allocation with restricted assignments, humanitarian aid distribution, and more.
    Historically, online algorithms in these settings have been evaluated via their \emph{competitive ratio}.
    Objective-specific primal-dual analysis is often used to prove competitive ratio guarantees, and these guarantees are asymptotically optimal as the number of agents grows infinitely large.
    
    We take a different approach by modeling equitable online allocation as a preordered game in which allocation outcomes are compared directly using tools from \emph{majorization} theory.
    Further, we define a worst-case optimality condition called \emph{majorization minimax optimality} (\textsc{MMO}), which requires an algorithm to always produce an allocation outcome at least as equitable as an allocation outcome that could be forced on a deterministic alternative algorithm.
    As a corollary, \textsc{MMO} algorithms enjoy minimax optimal guarantees for natural benchmarks in online settings such as competitive ratios and $\alpha$-regret for a wide range of equity-promoting objectives.
    Further, these minimax optimality guarantees extend to randomized alternative algorithms under a mild concavity condition.
    Finally, we show that a natural generalization of the well-known \textsc{Water-Filling} algorithm is universally minimax optimal.
    This algorithm greedily equalizes agent loads.
\end{abstract}


\input{sections/intro/start}
\input{sections/intro/universality}
\input{sections/intro/preordered_game}
\input{sections/intro/related_work}
\input{sections/intro/tech_overview}

\input{sections/worst_case/start}
\input{sections/worst_case/maj_cond}
\input{sections/worst_case/counterfact_graph}
\input{sections/worst_case/meta_graph}
\input{sections/worst_case/completing_proof}

\input{sections/wf_vs_alt/start}
\input{sections/random_alts/start}
\input{sections/comp_ratios/start}

\section*{Acknowledgments}
We thank Balasubramanian (Balu) Sivan for his proof, generated in conversation with an internal version of Google's Gemini LLM, showing that the fractional matching competitive ratio sequence is non-increasing (\Cref{obs:match_cr_noninc}).
The authors used ChatGPT-5.6, ChatGPT-6.0, and several versions of Gemini-3 to develop portions of this work.
These LLMs were used to prove supporting lemmas and observations (i.e., \Cref{lem:alt_maj_cond,lem:maj_pres} and other proofs in the Appendix), to compute competitive ratio bounds, to generate examples of \mmo-consistent payoffs, and for writing assistance.

\bibliographystyle{plainnat} 
\bibliography{references}

\clearpage
\appendix
\input{appendix/additional_prelim/start}
\input{appendix/additional_prelim/majorization}
\input{appendix/additional_prelim/polymatroids}
\input{appendix/additional_prelim/generalized_setting}
\input{appendix/additional_prelim/waterfill}
\input{appendix/additional_prelim/payoffs}

\input{appendix/deferred_proofs/start}
\input{appendix/deferred_proofs/mmo}
\input{appendix/deferred_proofs/comp_ratios}

\end{document}

%% file: header.tex
\usepackage{xspace}
\usepackage{hyperref}
\usepackage{cleveref}
\usepackage{enumitem}
\usepackage{booktabs}

\usepackage{xcolor}
\usepackage{soul}
\usepackage[]{color-edits}
\addauthor[Ram]{rd}{blue}
\addauthor[Sid]{sb}{teal}
\addauthor[Bobby]{rk}{magenta}
\addauthor[AI]{ai}{red}

\usepackage{algorithm}
\usepackage{algpseudocode}

\newtheorem{observation}{Observation}
\Crefname{observation}{Observation}{Observations}

\newcommand{\waterfill}{\textsc{water-filling}\xspace}
\newcommand{\mmo}{\textsc{MMO}\xspace}
\newcommand{\alg}{\mathcal{A}\xspace}
\newcommand{\wf}{\textsc{wf}\xspace}
\newcommand{\opt}{\textsc{opt}}
\newcommand{\feas}{\textsc{Feas}}

\newcommand{\inc}{\textsc{Inc}}

\newcommand{\poly}{\text{poly}}

\newcommand{\mbf}[1]{\mathbf{#1}}
\newcommand{\wb}[1]{\widebar{#1}}
\newcommand{\wh}[1]{\widehat{#1}}

\newcommand{\calB}{\mathcal{B}}

\newcommand{\calJ}{\mathcal{J}}

\newcommand{\calR}{\mathcal{R}}
\newcommand{\E}{\mathbb{E}}
\newcommand{\N}{\mathbb{N}}
\newcommand{\R}{\mathbb{R}}

\newcommand{\bell}{\bm{\ell}}
\newcommand{\define}{\coloneq}
\newcommand{\1}[1]{\bm{1}\left\{#1\right\}}
\newcommand{\pp}[1]{\left(#1\right)_{+}}

\newcommand{\vareps}{\varepsilon}

\providecommand{\halmos}{}

\definecolor{req1}{RGB}{166, 206, 227}
\definecolor{req2}{RGB}{178, 223, 138}
\definecolor{req3}{RGB}{253, 191, 111}
\definecolor{req4}{RGB}{251, 154, 153}

\definecolor{req1txt}{RGB}{31, 120, 180}
\definecolor{req2txt}{RGB}{51, 160, 44}
\definecolor{req3txt}{RGB}{217, 95, 2}
\definecolor{req4txt}{RGB}{203, 24, 29}

\newcommand{\blue}{\textcolor{req1txt}{\textbf{blue}}\xspace}
\newcommand{\green}{\textcolor{req2txt}{\textbf{green}}\xspace}
\newcommand{\orange}{\textcolor{req3txt}{\textbf{orange}}\xspace}
\newcommand{\red}{\textcolor{req4txt}{\textbf{red}}\xspace}

%% file: sections/intro/start.tex
\section{Introduction}\label{sec:intro}
Allocation of divisible resources (goods or chores) to agents is a fundamental problem in operations research and algorithm design.
In many applications, resources must be assigned irrevocably as they arrive, under uncertainty about future supply and operational constraints that limit how resources may be distributed. Nevertheless, the resulting allocation should remain equitable.

We investigate settings in which feasible allocations possess a natural combinatorial structure: the maximum quantity that can be allocated to a subset of agents is monotone and exhibits diminishing marginal increments.
Formally, the feasible allocations of each arrival form a \emph{polymatroid base polytope}.
This framework captures the following dynamic resource allocation settings, which we formalize in \Cref{app:subsubsec:additional_prelim:polymatroids:examples}.

\noindent{\bf Restricted Resource Allocation:}
There are $n$ agents and dynamically arriving resources.
Upon arrival, each resource reveals its quantity and a set of compatible agents.
Its quantity must then be irrevocably distributed among the compatible agents.
The goal is to balance the cumulative allocations of agents.

\noindent{\bf Batched and Restricted Resource Allocation:}
In the batched variant, multiple resources arrive simultaneously.
Upon the arrival of a batch, the quantities and compatible sets of all resources in the batch are revealed, after which the entire batch must be irrevocably allocated.
Again, the goal is to allocate resources so the total quantity assigned to agents is balanced.

\noindent{\bf Humanitarian Aid Distribution:}
Over several periods, aid suppliers distribute supplies to $n$ service centers through a capacitated supply network.
To mitigate shortages, the goal is to distribute aid equitably across service centers over the full planning horizon.
In each period, feasible deliveries are constrained by supplier inventories and shipping-route capacities.

In dynamic allocation settings, when we must design allocations without knowledge of future operational constraints, we investigate which allocation policies are \emph{minimax optimal}:  which policies are as equitable as possible in the worst case?
It would appear that this goal is underspecified; surely the answer depends on the criteria used to evaluate equitable allocations.
The main message of this paper is that, despite the question’s ambiguity, it has an unambiguous answer: the well-known and widely used \waterfill algorithm, which greedily equalizes loads.

To date, the ubiquity of \waterfill \ -- also known as max-min fairness or resource balancing -- has largely been explained through competitive analyses of specific objectives in the special case where each resource may be fractionally divided among compatible agents (i.e., identical machines with restricted assignments).
The derived guarantees are often optimal only asymptotically, as the number of agents grows large.
These results suggest several questions: why is a simple greedy balancing rule optimal for so many applications in different parameter regimes? How far does its optimality extend? And what structural properties allow \waterfill to be optimal in dynamic allocation settings?

%% file: sections/intro/universality.tex
\subsection{Universality}\label{subsec:intro:universality}
Our results address these questions by proving that the optimality of \waterfill is universal in several distinct senses.

\noindent {\bf Objective Universality: } 
Water-Filling is optimal under a broad class of equity-promoting objectives.
Such an objective weakly improves when resources are transferred from a higher-load agent (Alice) to a strictly lower-load agent (Bob), thereby making the load distribution more equitable.
In some cases, we require an additional mild curvature constraint, such as convexity or concavity.

\noindent {\bf Benchmark Universality: }
Analysis in online settings typically compares the performance of an algorithm to that of an offline optimal solution.
This comparison usually takes one of several forms, including competitive ratios for multiplicative guarantees, regret for additive guarantees, and $\alpha$-regret for mixed additive--multiplicative guarantees.
We refer to these forms of comparison as \emph{benchmarks}.
We show that \waterfill is simultaneously optimal for all of these benchmarks; it does not need to be tailored to a particular form of comparison.

\noindent {\bf Parameter Regime Universality: }
The optimality of \waterfill persists across many parameter regimes.
Particularly, optimality persists after fixing the hindsight-optimal load vector up to a relabeling of the agents.
This restriction additionally fixes the number of agents and the total quantity of resources arriving over time.
Consequently, foreknowledge of these parameters cannot improve upon the worst-case guarantees of \waterfill.


Strikingly, \waterfill achieves these forms of universality while remaining oblivious to problem specification.
The policy responds to the current agent loads and the feasible allocations for the current requests; it need not know the objective, benchmark, or parameter regime.
Nevertheless, this simple myopic policy is simultaneously minimax optimal across all these choices.

%% file: sections/intro/preordered_game.tex
\subsection{Achieving Universality: A Preordered Resource Allocation Game}\label{subsec:intro:techniques}
In this section, we formalize our setting, introduce the \waterfill algorithm, and provide intuition for our main result.
To streamline our exposition, the main body of the paper focuses on the special case of restricted resource allocation.
All the stated results hold when the feasible allocations on a request form a polymatroid base polytope.
\Cref{app:subsec:additional_prelim:setting} formulates this general setting and \Cref{app:subsec:deferred_proofs:mmo} extends our analysis.

\subsubsection{Setting}
Our setting is a dynamic resource allocation game between an algorithm designer and an adversary on a system with $n$ agents.
The adversary designs a request sequence $\calR = (R_1,\dots, R_m)$ with variable length $m\in\N$ of their choosing.
The requests arrive one at a time.
Upon the arrival of the $t^{\text{th}}$ request $R_t$, the algorithm designer irrevocably selects, possibly at random, a feasible allocation $\mbf{x}_t\in R_t$, where $\mbf{x}_t(i)$ denotes the amount of the resources allocated to agent $i$ on the $t^{\text{th}}$ request.
In general, $R_t$ may be a \emph{polymatroid base polytope}, but we restrict the main text to the special case when $R_t$ is a \emph{scaled simplex}, corresponding to restricted resource allocation.
\Cref{app:subsec:additional_prelim:setting} extends the model to polymatroid base polytopes.

In the scaled simplex case, each request $R_t$ has an associated resource quantity $q_t \ge 0$ and a non-empty set of compatible agents $C_t \subseteq [n]$, where $[n]\define \{1,\dots, n\}$.
The algorithm designer observes $q_t$ and $C_t$ when the request arrives.
A feasible allocation divides the quantity $q_t$ among compatible agents.
Namely, the set of feasible allocations, which we may denote as $\Delta(C_t, q_t)$ to specify parameters, contains $\mbf{x}_t\in\R_{\ge 0}^n$ satisfying:
\begin{itemize}
    \item {\bf Compatibility:} $\mbf{x}_t(i) = 0$ for all $i\notin C_t$
    \item {\bf Full Distribution:} $\sum_{i=1}^{n}\mbf{x}_t(i) = q_t $
\end{itemize}

When the algorithm designer employs algorithm $\alg$ on request sequence $\calR$, the resulting load vector is $\alg(\calR) \define \sum_{t=1}^{m} \mbf{x}_t$, and this load vector records the total resources allocated to each agent.
We denote the intermediate load vector after request $t$ by $\bell_{t} \define \sum_{s=1}^{t}\mbf{x}_s$ with $\bell_0 = \mbf{0}$.
Finally, $\feas(\calR) \define \{\sum_{t=1}^{m}\mbf{y}_t \mid \mbf{y}_t \in R_t, \forall t\}$ is the set of all load vectors that could have been produced in hindsight.
We assume all algorithms $\alg$ are deterministic, unless otherwise stated. 

The goal of the algorithm designer is to produce a load vector $\alg(\calR)$ that is equitable relative to the most equitable load vector that was feasible in hindsight (i.e., the most equitable vector in $\feas(\calR)$).
Before formalizing this goal, we introduce \waterfill as a natural load balancing algorithm and explain how scalar payoffs are traditionally used to evaluate the equitability of allocations.

\subsubsection{The \waterfill Algorithm}\label{subsubsec:intro:preorded_game:Wf}
The myopic \waterfill algorithm chooses allocations to balance the intermediate loads on agents.

\begin{definition}[Water-Filling]\label{def:wf}
    The (deterministic) \waterfill algorithm proceeds as follows on a request sequence composed of scaled simplex constraints $\calR = (R_t)_{t\in [m]}$ where all $t$ satisfy $R_t = \Delta(C_t, q_t)$ for some compatibility $C_t\subseteq [n]$ and quantity $q_t \ge 0$. 
    After producing allocations $\mbf{x}_1,\dots, \mbf{x}_{t-1}$ on the first $t-1$ requests to yield intermediate load vector $\bell_{t-1}\define \sum_{s=1}^{t-1}\mbf{x}_s$, on the arrival of the $t^{\text{th}}$ request, the \waterfill algorithm selects the feasible allocation $\mbf{x}_t$ that maximizes the minimum load on compatible agents.
    Formally, it selects $\mbf{x}_t\in R_t = \Delta(C_t, q_t)$ maximizing:
    \[
        \min_{i\in C_t} \bell_{t-1}(i) + \mbf{x}_{t}(i)
    \]
    Notably, an allocation $\mbf{x}_t$ always exists since it is an optimum of a convex optimization problem with a compact and non-empty feasible region.
\end{definition}
We generalize this algorithm in \Cref{app:subsec:additional_prelim:wf} to achieve universal optimality guarantees when requests are more generally allowed to be a polymatroid base polytope.
Finally, we use $\wf(\calR) \define \sum_{t} \mbf{x}_t$ to denote the load vector produced by \waterfill on request sequence $\calR$.

\subsubsection{Equitable Allocation}
A substantial body of prior work, including \citet{banerjee2022online, feige2020tighter, hathcock2024online, karp1990optimal, mehta2007adwords, mehta2013online, patton2026concave}, evaluates online algorithms through competitive analysis.
This approach assigns a scalar payoff to the dynamic resource allocation game, thereby making it zero-sum.
An objective $f:\R_{\ge 0}^n \to \R_{\ge 0}$ measures the quality of a load vector.
When the algorithm designer deploys an algorithm $\alg$, and the adversary chooses a request sequence $\calR$, the payoff of the algorithm designer is the ratio of the performance of her algorithm and that of the best load vector in hindsight:
\[
    \textsc{CR-Payoff}_f(\alg, \calR) \define \frac{f(\alg(\calR))}{\sup_{\bell^* \in \feas(\calR)}f(\bell^*)}
\]
We define this payoff to be $1$ when the denominator is $0$.

The algorithm designer seeks to maximize her payoff, while the adversary seeks to minimize it.
The goal is to maximize the worst-case payoff of an algorithm, or \emph{competitive ratio} in this case:
\[
    \textsc{CR}_f(\alg) \define \inf_{\calR} \textsc{CR-Payoff}_f(\alg, \calR)
\]
These works typically seek constant, or near-constant, competitive ratios.
In particular, a substantial line of work culminating in \citet{patton2026concave} investigates which feasibility constraints and objectives (including objectives that capture considerations beyond equity) admit the canonical $1-1/e$ competitive-ratio guarantee.

Our main insight in the equitable allocation setting arose from asking a simple question: why should outcomes in the dynamic allocation game be evaluated through a single scalar payoff?
The game produces a rich, high-dimensional space of outcomes.
When the algorithm designer employs $\alg$, and the adversary chooses a request sequence $\calR$, the outcome of the game is the pair
\[
    (\alg(\calR), \feas(\calR))
\]
consisting of the load vector produced by the algorithm and the set of load vectors feasible in hindsight.
A scalar payoff conveniently summarizes this outcome with an interpretable value.
But what is lost in this reduction?
Why should any particular scalar payoff adequately capture the relative equity of two outcomes?
And, more fundamentally, does reducing game outcomes to scalars faithfully represent our goal of designing equitable algorithms?

We offer an alternative approach that compares game outcomes directly rather than first mapping them to scalar payoffs.
Specifically, we compare strategy profiles $(\alg, \calR)$ through the equity of their induced outcome $(\alg(\calR), \feas(\calR))$.
This approach raises three questions:
What does it mean for one game outcome to be more equitable than another?
How should worst-case analysis be extended to games without scalar payoffs?
And is there an algorithm that provides meaningful guarantees under a reasonable notion of equity over these outcomes?

To compare outcome equity, we rely on \emph{majorization} theory.
Majorization is a reflexive and transitive relation -- a preorder -- that compares the equity of vectors.
It is characterized by the Pigou-Dalton, or Robin Hood, transfer principle: transferring resources from the wealthy to the poor, thereby narrowing their disparity, produces a more equitable allocation \citep{arnold1987majorization,marshall2011majorization}.
There are many equivalent definitions of majorization.
We use a cumulative sum formulation, in which $\mbf{x}^{\uparrow} $ denotes the vector equivalent to $\mbf{x}\in \R_{\ge 0}^n$ up to permutation of its elements, in increasing order: $\mbf{x}^{\uparrow}(1)\le \dots \le \mbf{x}^{\uparrow}(n)$.
\begin{definition}[Majorization]\label{def:maj}
    Fix vectors $\mbf{x}, \mbf{y}\in R_{\ge 0}^n$ with $\sum_{i=1}^{n} \mbf{x}(i) = \sum_{i=1}^{n}\mbf{y}(i)$.
    We say $\mbf{x}$ is majorized by $\mbf{y}$, denoted as $\mbf{x}\preceq \mbf{y}$, if the following holds for all $k$:
    \[
        \sum_{i=1}^{k} \mbf{x}^{\uparrow}(i) \ge \sum_{i=1}^{k} \mbf{y}^{\uparrow}(i)
    \]
\end{definition}
Importantly, vectors lower in the majorization order are more equitable.
In our cumulative sum definition, this means there is more load on the low-load elements of the vector.
If $\mbf{x}$ and $\mbf{y}$ are equivalent up to permutation of their elements, or equivalently $\mbf{x}\preceq \mbf{y}$ and $\mbf{x}\succeq \mbf{y}$, we write $\mbf{x} \sim \mbf{y}$.

To apply majorization to compare game outcomes, we make several key observations.
First, we consider benchmarks that compare the algorithm's load vector to the most equitable hindsight load vector, rather than the entire set of feasible hindsight load vectors $\feas(\calR)$.
In \Cref{obs:hindsight_opt}, we show that every request sequence admits such a load vector: $\feas(\calR)$ contains a unique least majorized\footnote{
    A least majorized vector $\mbf{x}$ of a set $S$ satisfies $\mbf{x} \preceq \mbf{y}$ for all $\mbf{y}\in S$.
} load vector -- that is, a load vector 
$\opt(\calR)$ such that $\opt(\calR) \preceq \bell$ for every $\bell \in \feas(\calR)$.
We therefore represent the equity-relevant components of an outcome by the pair $(\alg(\calR), \opt(\calR))$.
We suggest a natural comparison: when two profiles yield identically equitable hindsight optimal load vectors, then the profile producing the more equitable algorithmic load vector should be preferred.
\begin{definition}[Profile Equitability]
    A strategy profile $(\alg, \calR)$ is more equitable than a profile $(\alg', \calR')$ if:
    \[
        \alg(\calR) \preceq \alg'(\calR')
        \quad\text{and}\quad
        \opt(\calR) \sim \opt(\calR')
    \]
    We write $(\alg,\calR) \trianglelefteq (\alg', \calR')$ and note that this relation is a preorder on strategy profiles.
\end{definition}

With a notion of equity on strategy profiles established, we define worst-case optimality.
We adopt a best-response interpretation: every outcome produced by \waterfill is at least as equitable as some outcome that an adversary can force against any alternative algorithm.
We call this property \emph{majorization minimax optimality}\footnote{
    An \mmo algorithm is the most preferred strategy under a derived preference in an ordered game \citep{rozen2006category}.
    The authors formulated the \mmo property before learning of this prior work.
} (\mmo).

\begin{tcolorbox}
    \begin{theorem}\label{thm:wf_mmo}
        The \waterfill algorithm is majorization minimax optimal.
        Specifically, for every request sequence $\calR$ and deterministic alternative algorithm $\wb{\alg}$, there exists a request sequence $\wb{\calR}$ satisfying:
        \[
            (\wf, \calR) \trianglelefteq (\wb{\alg}, \wb{\calR})
        \]
    \end{theorem}       
\end{tcolorbox}

The most important consequence of \mmo is that \waterfill is worst-case optimal for any scalar payoff consistent with the preorder $\trianglelefteq$ on strategy profiles.
\begin{definition}[\mmo-consistent Payoff]\label{def:mmo_cons_payoff}
    A payoff $\phi$ mapping strategy profiles to real values is $\mmo$-consistent if
    \[
        (\alg, \calR) \trianglelefteq (\wb{\alg}, \wb{\calR})
        \text{   implies   }
        \phi(\alg,\calR) \ge \phi(\wb{\alg}, \wb{\calR})
    \]
\end{definition}

\begin{corollary}\label{cor:minimax_opt}
    Fix a load vector $\bell^* \in \R_{\ge 0}^n$ and a deterministic alternative algorithm $\wb{\alg}$.
    Then, simultaneously for all \mmo-consistent payoffs $\phi$, the \waterfill algorithm satisfies:
    \[
        \inf_{\calR: \opt(\calR)\sim \bell^*} \phi(\wf, \calR) \ge \inf_{\calR: \opt(\calR)\sim \bell^*} \phi(\wb{\alg}, \calR)
    \]
\end{corollary}
\Cref{cor:minimax_opt} immediately implies \waterfill optimality for \mmo-consistent payoffs in a wide variety of parameter regimes.
Namely, fixing $\opt(\calR)$ up to permutation fixes the number of agents, constrains the total arriving quantity $\sum_{i=1}^{n}\bell^*(i)$, and imposes the stronger requirement that the hindsight optimal load vector must have a prescribed form up to relabeling of the agents.

Another consequence of \mmo is objective and benchmark universality.
In particular, we can encode an objective and a benchmark as an \mmo-consistent payoff.
A large class of objectives that are conducive to \mmo-consistency are those monotone in the majorization order.
\begin{definition}\label{def:schur_concave}
    A function $f:\R_{\ge 0}^n\to \R_{\ge 0}$ is Schur-concave if $\mbf{x} \preceq \mbf{y}$ implies $f(\mbf{x}) \ge f(\mbf{y})$.
\end{definition}
Many natural maximization objectives are Schur-concave, such as the unit demand objective $\sum_{i=1}^{n} \min(1, \bell(i))$ which models fractional matching, the Nash Social Welfare objective $\left(\prod_{i=1}^{n} \bell(i) \right)^{1/n}$, and the Egalitarian Welfare objective $\min_{i} \bell(i)$.
The following observation converts \mmo into optimal competitive ratio, regret, and $\alpha$-regret guarantees for every Schur-concave maximization objective.

\begin{observation}\label{obs:mmo_consistent_examples}
    For Schur-concave $f$, the following functions mapping profiles $(\alg, \calR)$ to the reals are \mmo-consistent payoffs:
    \begin{description}[align=left, labelwidth=6.5cm, leftmargin=1cm, labelindent=1cm]
        \item[Competitive Ratio Payoff:] $\textsc{CR-Payoff}_f(\alg, \calR) \define f(\alg(\calR)) / f(\opt(\calR))$
        \item[Negated Regret Payoff:] $f(\alg(\calR)) - f(\opt(\calR))$
        \item[Negated $\alpha$-regret Payoff for $\alpha > 0$:] $f(\alg(\calR)) - \alpha\cdot f(\opt(\calR))$
    \end{description}
\end{observation}
To verify the observation, suppose that $(\alg, \calR) \trianglelefteq (\wb{\alg}, \wb{\calR})$.
This guarantees $\opt(\calR)\sim \opt(\wb{\calR})$, so Schur-concavity of $f$ gives:
\[
    f(\opt(\calR)) = f(\opt(\wb{\calR}))
\]
Further, the relation $\alg(\calR) \preceq \wb{\alg}(\wb{\calR})$ implies
\[
    f(\alg(\calR)) \ge f(\wb{\alg}(\wb{\calR}))
\]
From these, it is immediate that the three described payoffs are \mmo-consistent.

Because regret and $\alpha$-regret are minimization benchmarks, we present them as maximization payoffs by considering their negations.
Additional examples of \mmo-consistent payoffs are provided in \Cref{app:additional_prelim:payoffs} including examples of benchmarks with minimization objectives, such as the sum of squared loads:
\[
    \sum_{i\in [n]} \mbf{x}(i)^2
\]

%% file: sections/intro/related_work.tex
\subsection{Related Work}\label{subsec:intro:related_work}
Our work builds on \citet{banerjee2026water}, who initiated universal optimality via majorization for scaled simplices, and \citet{vuong2026optimal}, who studied indivisible resources under discrete polymatroids.
We streamline the majorization analysis in \citet{banerjee2026water} via counterfactual transport plans, extend universal optimality of \waterfill to general polymatroid base polytopes, and formalize its scope across objectives, benchmarks, and randomized competitors.
Our results generalize theirs in every way, except that their optimality guarantees persist even when request sequences are restricted to a specific number of requests.

\noindent\textbf{Equitable Allocations and Majorization:}
Majorization has been used to characterize equitable allocations in economics~\citep{dutta1989concept} and operations research, including least-majorized flows and polymatroid bases~\citep{veinott1971least,megiddo1974optimal,fujishige1980lexicographic,tamir1995least}, alongside OR work on lexicographic equity~\citep{luss1999equitable} and the price of fairness~\citep{bertsimas2011price}.
It has also been applied to offline integral allocation~\citep{harvey2003semi}, approximate fairness and online load balancing~\citep{bhargava2001using,goel2005approximate,kumar2006fairness}, and strategic allocation~\citep{banerjee2024fair,banerjee2025majorized,bai2025fair}.
We extend this perspective to exact minimax online fractional allocation.

\noindent\textbf{Online Matching and Fractional Resource Allocation:}
Building on online bipartite matching~\citep*{karp1990optimal} -- see \citet{mehta2013online} for a survey -- \waterfill yields asymptotically optimal competitive ratios for online $b$-matching and AdWords \citep{kalyanasundaram2000bmatch,mehta2007adwords}, while OR models study dynamic allocation with weights, assortments, or partial predictability \citep{ma2020algorithms,hwang2021online}.
Most closely related, \citet{feige2020tighter} identifies the upper-triangular graph as worst-case for \waterfill in fractional matching.
Our majorization framework generalizes this structure beyond matching and suggests broader versions of the minimax conjecture of \citet{karp1990optimal}.
A complementary line obtains competitive ratios for concave utilities or submodular constraints via primal-dual and dual-fitting analyses \citep{devanur2012online,hathcock2024online,patton2026concave}, whereas we derive tight guarantees across objectives from a single majorization comparison.

\noindent\textbf{Scheduling and Universal Guarantees:}
In scheduling and load balancing, majorization underpins policies with simultaneous approximate guarantees across fairness measures and $\ell_p$ norms \citep{kleinberg1999fairness,azar1994balanced,goel2005approximate}.
Recent work develops offline minimum-norm approximations \citep{chakrabarty2019approximation,chakrabarty2019simpler}, online algorithms for general symmetric norms \citep{kesselheim2023online}, and learning-augmented frameworks \citep{banerjee2022online,cohen2023general}.
Richer feasibility constraints or indivisible jobs limit these models to approximate or objective-dependent guarantees rather than exact universal optimality.

\noindent\textbf{Exact Minimax Optimality:}
Exact, non-asymptotic minimax online algorithms are rare, appearing in prediction~\citep{cover1965binary,gravin2016towards}, online linear optimization~\citep{mcmahan2013minimax}, ski rental~\citep{karlin1994competitive}, and paging~\citep{sleator1985amortized,achlioptas2000competitive}.
We add \waterfill to this small family while establishing exact optimality simultaneously across equity-promoting objectives and benchmarks.

%% file: sections/intro/tech_overview.tex
\subsection{Technical Overview and Auxiliary Results}\label{subsec:intro:start}
This section has four parts.
First, we introduce notation.
Second, we outline our two supporting theorems that imply \waterfill is \mmo.
Third, we extend our \mmo guarantees to consider randomized alternative algorithms.
Finally, we consider when the resource allocation game has an \mmo-consistent scalar payoff.
For such payoffs, we reduce game value calculation under the \mmo-consistent payoff to a non-convex optimization problem, and we find closed-form solutions for this game value for several notable competitive ratio examples.

\subsubsection{Notation}
Throughout, we denote the set $[i:j] = \{i,\dots, j\}$ for integers $i \le j$.
For a vector $\mbf{x}\in\R^n$ and subset $A\subseteq [n]$ we denote $\mbf{x}(A) = \sum_{i\in A} \mbf{x}(i)$.
The vector $\mbf{x}^{\uparrow}$ is equivalent to $\mbf{x}\in R^n$ up to permutation with $\mbf{x}^{\uparrow}(1)\le \cdots\le \mbf{x}^{\uparrow}(n)$.
The set of vectors $\calR_{\inc}^n$ contains $\mbf{x}\in \R_{\ge 0}^n$ with $\mbf{x}(1) \le \dots \le \mbf{x}(n)$ and $\mbf{x}(n) > 0$.
We use $\1{\cdot}$ to denote the indicator function that takes the value $1$ when the input predicate is true and $0$ otherwise.
Further, $A + B = \{a + b\}_{a\in A, b\in B}$ denotes the Minkowski sum of two vector sets $A,B\subseteq \R^n$.
Finally, the zero vector is $\mbf{0}$.

\subsubsection{Supporting Theorems}\label{subsubsec:intro:supporting_thms}
The majorization minimax optimality of \waterfill (\Cref{thm:wf_mmo}) is the composition of two supporting theorems.
The first theorem shows that a structured family of \emph{nested} request sequences is the worst-case for the \waterfill algorithm.
The second theorem establishes that \waterfill performs more equitably on request sequences with this nested structure.
\begin{definition}[Nested Request Sequence]
    A request sequence $\calR = (R_1,\dots, R_m)$ is said to be nested if each request is a scaled simplex: $R_t = \Delta(C_t, q_t)$ for real value $q_t\in \R_{\ge 0}$ and non-empty compatibilities $C_t \subseteq [n]$.
    Further, the compatibilities must be nested: $C_1 \supseteq \dots \supseteq C_m$.
\end{definition}

\begin{definition}[Ostensible Worst-Case Request Sequences]
    The ostensible worst-case request sequence parameterized by load vector $\bell^*\in \R_{\inc}^n$ is a length $n$ sequence $\calR_{\bell^*} = (R_1,\dots, R_n)$, where the $t^{\text{th}}$ request is the scaled simplex $R_t = \Delta([t:n], \bell^*(t))$.
\end{definition}

The family of ostensible worst-case request sequences has several notable properties proven in \Cref{app:subsubsec:deferred_proofs:mmo:request_sequences}.
\begin{observation}[Nestedness]\label{obs:worst_case_is_nested}
    For any $\bell^*\in\R_{\inc}^n$, the worst-case sequence $\calR_{\bell^*}$ is nested.
\end{observation}
\begin{observation}[Hindsight Load Vector]\label{obs:worst_case_hindsight_load}
    For any $\bell^*\in\R_{\inc}^{n}$, we have $\opt(\calR_{\bell^*})\sim\bell^*$.
\end{observation}

The first supporting theorem, and our main technical innovation, is that the \waterfill algorithm performs least equitably on the family of ostensible worst-case request sequences.
\begin{theorem}\label{thm:worst_case}
    For any request sequence $\calR$ with $\opt(\calR)\sim \bell^*\in\R_{\inc}^n$, the \waterfill algorithm performs more equitably on $\calR$ than on $\calR_{\bell^*}$:
    \[
        (\wf, \calR) \trianglelefteq (\wf, \calR_{\bell^*})
    \]
\end{theorem}
Recall that $(\wf,\calR)\trianglelefteq (\wf,\calR_{\bell^*})$ when $\opt(\calR)\sim \opt(\calR_{\bell^*})$ and $\wf(\calR) \preceq \wf(\calR_{\bell^*})$.
The first condition, $\opt(\calR)\sim \opt(\calR_{\bell^*})$, is already established since $\opt(\calR_{\bell^*}) \sim\bell^*$ by \Cref{obs:worst_case_hindsight_load}.
To argue that $\wf(\calR)$ is majorized by $\wf(\calR_{\bell^*})$, we use $\bell^*$ as an intermediary.
We use direct calculation to characterize the pair $\wf(\calR_{\bell^*})$ and $\bell^*$.
Our main technical innovation is analyzing $\wf(\calR)$ and $\bell^*$.
In each round of the allocation game $t$, we define a transport plan between the \waterfill allocation $\mbf{x}_t\in R_t$ and an allocation $\mbf{y}_t\in R_t$ that is optimal in hindsight (i.e., $\bell^*\sim \sum_{t} \mbf{y}_t$).
Then we consider each round level transport simultaneously and apply Gale's Demand Theorem, a specialization of max-flow min-cut, to relate the vectors $\wf(\calR) = \sum_t \mbf{x}_t$ and $\bell^*\sim\sum_t \mbf{y}_t$.

The second supporting theorem compares the \waterfill algorithm to any alternative deterministic algorithm on nested request sequences.
\begin{theorem}\label{thm:wf_vs_alt}
    For every nested request sequence $\calR$ and alternative deterministic algorithm $\wb{\alg}$, there is a nested sequence $\wb{\calR}$ for which:
    \[
        (\wf,\calR) \trianglelefteq (\wb{\alg}, \wb{\calR})
    \]
\end{theorem}
We produce $\wb{\calR}$ by relabeling the agents of $\calR$, so that when $\wb{\alg}$ assigns low load to an agent, they do not have additional opportunities to receive load in future requests.
Via induction over rounds, we can show that the intermediate load vector produced by \waterfill on $\calR$ is lower in the majorization order than that of $\wb{\alg}$ on $\wb{\calR}$.

\subsection{Randomized Alternative Algorithms}\label{subsec:intro:random_algs}
Our \mmo guarantee extends to consideration of randomized alternative algorithms $\wb{\alg}$.
The expected allocation made by the randomized algorithm $\wb{\alg}$ constitutes a feasible allocation by the convexity of requests.
Thus, there is a deterministic algorithm $\alg$ whose load vectors behave like the expected load vectors of $\wb{\alg}$.

\begin{observation}\label{obs:rand_to_det}
    For all randomized algorithms $\wb{\alg}$ there is a deterministic algorithm $\alg$ such that all request sequences $\calR$ satisfy:
    \[
        \alg(\calR) = \E\left[\wb{\alg}(\calR)\right]
    \]
    We call $\alg$, which will also be denoted as $\E\wb{\alg}$, the deterministic equivalent of $\wb{\alg}$.
\end{observation}

As a consequence of \Cref{obs:rand_to_det}, we can prove \waterfill is the minimax optimal algorithm for the allocation game even against randomized alternative algorithms when the payoff of the game is an \mmo-consistent payoff with an additional concavity assumption.

\begin{definition}\label{def:conc_payoff}
    A payoff $\phi$ mapping profiles $(\wb{\alg}, \calR)$ to real values is said to be concave if all randomized algorithms $\wb{\alg}$ and request sequences $\calR$ satisfy:
    \[
        \phi(\E\wb{\alg}, \calR) \ge \E[\phi(\wb{\alg}, \calR)]    
    \]
    where $\E\wb{\alg}$ is the deterministic equivalent of $\wb{\alg}$.
\end{definition}

\begin{corollary}\label{cor:rand_minimax_opt}
    Fix a load vector $\bell^*\in \R_{\inc}^n$ and a possibly randomized alternative algorithm $\wb{\alg}$.
    Then, simultaneously for payoffs $\phi$ that are \mmo-consistent and concave, the \waterfill algorithm satisfies:
    \[
        \inf_{\calR: \opt(\calR)\sim\bell^*} \phi(\wf, \calR) \ge \inf_{\calR: \opt(\calR)\sim\bell^*} \E\left[\phi(\wb{\alg}, \calR)\right]
    \]
\end{corollary}

The class of $\mmo$-consistent and concave payoffs is large.
For instance, this class includes all payoffs described in \Cref{obs:mmo_consistent_examples} with the additional assumption that the objective $f$ is concave.
More details are provided in \Cref{app:additional_prelim:payoffs}.

\subsection{Competitive Performance}\label{subsec:intro:comp_ratio}
Determining exact minimax optimal competitive ratios is often difficult, especially in restricted parameter regimes such as when the number of agents $n$ is fixed.
Such analysis requires saddle point optimization over algorithms and adversarial strategies in an online setting.
Our results resolve the allocation game when payoffs are \mmo-consistent and concave, such as the competitive ratio payoff equipped with a symmetric concave maximization objective: the algorithm designer should employ \waterfill, against which the adversary can restrict attention to the family of ostensible worst-case request sequences $\calR_{\bell^*}$.
Additionally, we further simplify the minimax optimal competitive ratio by showing that the \waterfill load vector on worst-case $\calR_{\bell^*}$ is linear in $\bell^*$.
\begin{lemma}\label{lem:worst_case_wf_closed_form_final}
    Define the Harmonic matrix $H\in \R_{\ge 0}^{n\times n}$ with:
    \[
        H(i, j) \define \frac{\1{i \ge j}}{n - j + 1}
    \]
    The load vector produced by \waterfill, for load vector $\bell^*\in\R_{\inc}^n$, satisfies: $\wf(\calR_{\bell^*}) = H\bell^*$.
\end{lemma}
Since \waterfill is minimax optimal for competitive ratio payoffs with symmetric concave objectives and we can simplify its output on its worst-case instance using \Cref{lem:worst_case_wf_closed_form_final}, we reduce minimax optimal competitive ratio analysis to a non-convex optimization problem.

\begin{corollary}\label{cor:minimax_comp_ratio}
    Let $f:\R_{\ge 0}^{n}\to \R_{\ge 0}$ be a function that is symmetric and concave on the scaled simplex $\Delta([n], q)$ for all $q$.
    In the resource allocation game with $n$ agents, when the algorithm designer may employ randomized algorithms $\alg$, we have:
    \[
        \sup_{\alg} \inf_{\calR} \E\left[\textsc{CR-Payoff}_f(\alg, \calR)\right]
        = \inf_{\bell^*\in \R_{\inc}^n} \frac{f(H\bell^*)}{f(\bell^*)}
    \]
    As in the definition of the $\textsc{CR-Payoff}_f$, the ratio is taken to be $1$ whenever $f(\ell^*) = 0$.
\end{corollary}
Further simplification is a purely symbolic optimization problem.
Thus, we effectively automate competitive analysis for equitable online allocation.

In particular, we use large language models (LLMs) to find exact or approximate bounds on the competitive ratio for several symmetric concave objectives.
These results are summarized in \Cref{table:cr} and proven in \Cref{app:subsec:deferred_proofs:comp_ratios}.

\begin{table}[htbp]
    \centering
    \caption{Minimax optimal competitive ratios of water-filling across objective classes (Section 4 and Appendix B.2).}
    \label{table:cr}
    
    \setlength{\tabcolsep}{12pt}
    \begin{tabular}{@{}lll@{}}
    \toprule
        \textbf{Objective Name}
        &\textbf{Objective Equation}
        &\textbf{Competitive Ratio} \\
    \midrule
        Symmetric Concave Objective \ref{obs:comp_ratio_lower_bound}
        &---
        &$\ge 1/n$ \\
    \addlinespace    
        Egalitarian Welfare \ref{obs:comp_ratio_egal_welfare}
        &$\min_{i \in [n]} \mathbf{x}(i)$
        &$1/n$ \\
    \addlinespace
        Nash Social Welfare \ref{obs:comp_ratio_nsw}
        &$\left(\prod_{i=1}^{n} \mathbf{x}(i)\right)^{1/n}$
        &$(n!)^{-1/n} \approx e/n$ \\
    \addlinespace
        Shannon Entropy \ref{obs:comp_ratio_entropy}
        &$-\sum_{i=1}^{n} \left(\frac{\mbf{x}(i)}{\mbf{x}([n])}\right) \ln\left(\frac{\mbf{x}(i)}{\mbf{x}([n])}\right)$
        &$1/2$ \\
    \addlinespace
        $p$-Power-Mean \ref{obs:comp_ratio_power_mean}
        &$\left(\frac{1}{n}\sum_{i=1}^{n} \mathbf{x}(i)^p\right)^{1/p}$
        &$\ge \max(p, 1/n)$ \\
    \addlinespace
        Fractional $b$-Matching \ref{obs:comp_ratio_match}
        &$\sum_{i=1}^{n} \min(b, \mathbf{x}(i))$
        &$\frac{1}{n} \sum_{i\in [n]} \min(1, h_n - h_{n-i})$ \\
    \bottomrule
    \end{tabular}
    
    \vspace{0.5em}
    \footnotesize\textit{Note:} The goal is to maximize each objective on $n > 1$ agents.
    The competitive ratio column gives the minimax optimal competitive ratio payoff $\sup_{\alg} \inf_{\calR} \E\left[\textsc{CR-Payoff}_f(\alg, \calR)\right]$ when $f$ is the maximization objective.
    The number next to each objective references the observation in which the bound is proven.
    For the $b$-matching objective, the constant $h_n \define \sum_{j\in[n]} 1/j$ is the $n^{\text{th}}$ harmonic number with $h_0 \define 0$.
    The $p$-Power-Mean objective requires $p\in (0,1]$ and the Fractional $b$-Matching objective assumes $b > 0$.
\end{table}

%% file: sections/worst_case/start.tex
\section{Water-Filling Majorization Minimax Optimality}\label{sec:worst_case}
We prove \Cref{thm:worst_case,thm:wf_vs_alt} and compose these theorems to establish that \waterfill is an \mmo algorithm (\Cref{thm:wf_mmo}).

\subsection{Nestedness is Worst-Case for Water-Filling}
In this section, we present our main technical contribution: a nested request sequence is the worst-case for the \waterfill algorithm (\Cref{thm:worst_case}).
For the entirety of this section, we fix a request sequence $\calR = (R_1,\dots, R_m)$ admitting the hindsight optimal load vector $\opt(\calR) \sim \bell^* \in \R_{\inc}^n$.
Further, we let $(\mbf{x}_t)_{t\in [m]}$ and $(\bell_t)_{t\in [m]}$ respectively be the allocations and intermediate load vectors of the \waterfill algorithm on request sequence $\calR$.
Our proof proceeds in two main steps.

\noindent{\bf A New Majorization Characterization: }
In \Cref{subsec:worst_case:maj_cond}, we specify the set of vectors majorized by the load vector $\wf(\calR_{\bell^*})$ parameterized by $\bell^*$.
Importantly, we offer a novel sufficient condition for majorization tailored to our subsequent flow analysis.

\noindent{\bf Transport Plans: }
In \Cref{subsec:worst_case:counterfact_graph,subsec:worst_case:meta_graph}, we relate the online load vector $\wf(\calR)$ to the offline benchmark $\bell^*$ using transport plans.
Since $\bell^*$ is feasible for $\calR$, there is a sequence of counterfactual allocations $(\mbf{y}_t)_{t\in [m]}$ that are optimal in hindsight.
First, in \Cref{subsec:worst_case:counterfact_graph}, we design a structured transport plan between the \waterfill allocation $\mbf{x}_t$ and the counterfactual allocation $\mbf{y}_t$, which we call the \emph{counterfactual transport plan}.
Second, \Cref{subsec:worst_case:meta_graph} considers a \emph{global transport plan} composed of each round-level counterfactual transport plan, to relate the \waterfill load vector $\wf(\calR) = \sum_{t}\mbf{x}_t$ to the hindsight optimal load vector $\bell^*\sim \sum_t\mbf{y}_t$.
We transfer structural properties of the counterfactual transport plans to the global transport plan to derive global constraints on $\wf(\calR)$ parameterized by $\bell^*$, matching the sufficient majorization condition in \Cref{subsec:worst_case:maj_cond}.

Notably, every part of the presented proofs holds when requests are polymatroid base polytopes, except for \Cref{lem:transport_plan_existence_simplex}, which establishes the existence of a counterfactual transport plan between \waterfill allocation $\mbf{x}_t$ and the counterfactual $\mbf{y}_t$ specifically when requests are scaled simplices.
In \Cref{lem:transport_plan_existence} provided in \Cref{app:subsubsec:deferred_proofs:mmo:counterfact_graph}, we show that these counterfactual transport plans exist when requests are more generally polymatroid base polytopes, and we use an extension of \waterfill.

%% file: sections/worst_case/maj_cond.tex
\subsubsection{Majorization by Ostensible Worst-Case Request Sequences}\label{subsec:worst_case:maj_cond}
We begin with a sufficient condition for majorization that yields a convenient characterization of the set of vectors majorized by $\wf(\calR_{\bell^*})$.
\begin{lemma}[Majorization by Load Thresholds]\label{lem:alt_maj_cond}
    For vectors $\mbf{x}, \mbf{y}\in \R_{\ge 0}^n$ with $\mbf{x}([n]) = \mbf{y}([n])$ the relation $\mbf{x} \preceq \mbf{y}$ is implied by the following inequalities holding for all $k\in [n]$:
    \begin{equation} \label{eq:lem:alt_maj_cond}
        \sum_{i\in [n]} \min(\mbf{x}^{\uparrow}(k), \mbf{x}(i))
        \ge  \sum_{i\in [n]} \min(\mbf{y}^{\uparrow}(k), \mbf{y}(i))
    \end{equation}
\end{lemma}
\begin{proof}{Proof of \Cref{lem:alt_maj_cond}.}
    For induction on $k\in [n]$ assume that $\mbf{x}^{\uparrow}([k]) \ge \mbf{y}^{\uparrow}([k])$ holds.
    Consider $k = 1$.
    We get:
    \begin{align*}
        &\sum_{i\in [n]} \min(\mbf{x}^{\uparrow}(1), \mbf{x}(i)) \ge \sum_{i\in [n]} \min(\mbf{y}^{\uparrow}(1) ,\mbf{y}(i)) \\
        &\Rightarrow n\cdot \mbf{x}^{\uparrow}(1) \ge n\cdot \mbf{y}^{\uparrow}(1)\\
        &\Rightarrow \mbf{x}^{\uparrow}(1) \ge \mbf{y}^{\uparrow}(1)
    \end{align*}
    Thus, we conclude the inductive claim for $k=1$.

    Now consider the claim for $k+1$.
    We simplify \Cref{eq:lem:alt_maj_cond} for $k+1$ by separating elements weakly greater than the threshold from those strictly below it.
    For vector $\mbf{x}$, we get:
    \begin{align}\label{eq:alt_maj_cond:2}
        &\sum_{i \in [n]} \min(\mbf{x}^{\uparrow}(k+1), \mbf{x}(i)) \\
        &= \mbf{x}^{\uparrow}([k]) + (n - k) \cdot \mbf{x}^{\uparrow}(k+1) \nonumber
    \end{align}
    The same equality holds if we replace $\mbf{x}$ with $\mbf{y}$.
    Now define the linear function $h_{\mbf{x}}$ as
    \[
        h_{\mbf{x}}(\lambda) \define \mbf{x}^{\uparrow}([k]) + \lambda\cdot \mbf{x}^{\uparrow}(k+1)  
    \]
    and define $h_{\mbf{y}}$ analogously for $\mbf{y}$.
    The induction hypothesis gives $h_{\mbf{x}}(0) \ge h_{\mbf{y}}(0)$ and inequality~\eqref{eq:lem:alt_maj_cond} rewritten using \Cref{eq:alt_maj_cond:2} gives $h_{\mbf{x}}(n - k) \ge h_{\mbf{y}}(n - k)$.
    Since these functions are linear, every $\lambda\in [0, n - k]$ must satisfy $h_{\mbf{x}}(\lambda) \ge h_{\mbf{y}}(\lambda)$.
    Taking $\lambda=1$ proves the inductive claim for $k+1$.
    Induction now implies $\mbf{x}^{\uparrow}([k]) \ge \mbf{y}^{\uparrow}([k])$ for all $k \in [n]$ and yields $\mbf{x} \preceq \mbf{y}$.
    \halmos
\end{proof}

Now, we use \Cref{lem:alt_maj_cond} to characterize the allocations made by \waterfill on an ostensible worst-case request sequence.
In \Cref{lem:worst_case_wf_closed_form_induction}, we use the characterization to simplify the expression in \Cref{lem:alt_maj_cond} for the \waterfill allocation on $\calR_{\bell^*}$.

Later, we use \Cref{lem:worst_case_wf_closed_form_final} to show $\wf(\calR_{\bell^*})$ can be expressed as a linear function applied to $\bell^*$.

\begin{lemma}[Water-Filling on Ostensible Worst-Case Request Sequences]\label{lem:worst_case_wf_closed_form_induction}
    Let $(\wh{\bell}_t)_{t\in [n]}$ be the intermediate load vectors of \waterfill on request sequence $\calR_{\bell^*}$.
    After $t\in [n]$ requests have been processed, the intermediate load of agent $i$ is:
    \[
        \wh{\bell_{t}}(i)
        = \sum_{s = 1}^{\min(i, t)} \frac{\bell^*(s)}{n - s + 1}
    \]
\end{lemma}

\begin{proof}{Proof of \Cref{lem:worst_case_wf_closed_form_induction}.}
    We induct on $t$ and assume the claim is true.
    Defining the initial load vector $\wh{\bell}_0 \define \vec{0}$, the claim holds for $t = 0$.
    Consider the $t+1^{\text{th}}$ request in $\calR_{\bell^*}$.
    This request has the form $\Delta([t+1: n], \bell^*(t+1))$ and our inductive assumption implies the load of agent $i\in [t:n]$ before the arrival of this request is:
    \[
        \wh{\bell}_t(i) = \sum_{s = 1}^{\min(i, t)} \frac{\bell^*(s)}{n - s + 1} = \sum_{s = 1}^{t} \frac{\bell^*(s)}{n - s + 1}
    \]
    We claim that the \waterfill algorithm plays the following allocation $\wh{\mbf{x}}_{t+1}$ on this request:
        \[
        \wh{\mbf{x}}_{t+1}(i) = \begin{cases}
            0 &i \in [t]\\
            \frac{\bell^*(t+1)}{n - t} &i\in[t+1:n]
        \end{cases}
    \]
    Direct calculation shows the load vector $\wh{\bell}_{t+1} = \wh{\mbf{x}}_{t+1} + \wh{\bell}_t$ satisfies the inductive claim.
    Trivially, $\wh{\mbf{x}}_{t+1}$ is feasible.
    Further, the minimum load it induces on compatible agents in $[t+1:n]$ is:
    \[
        \min_{i\in [t+1:n]} \wh{\bell}_t(i) + \wh{\mbf{x}}_{t+1}(i)
        = \sum_{s=1}^{t+1} \frac{\bell^*(s)}{n - s + 1}
    \]
    We use the fact that the average load of agents in $[t+1:n]$ after request $R_{t+1}$ is processed must be greater than or equal to the minimum load among these agents to complete the claim.
    The total load on these agents is:
    \[
        \bell^*(t+1) + \sum_{i\in [t+1:n]}\sum_{s=1}^{t} \frac{\bell^*(s)}{n - s + 1}
        = \sum_{s=1}^{t+1} \frac{(n - t)\bell^*(s)}{n - s + 1}
    \]
    Thus, the average of this total over agents in $[t+1:n]$ is exactly the minimum load achieved by allocation $\mbf{x}_{t+1}$.
    The allocation $\wh{\mbf{x}}_{t+1}$ is the \waterfill allocation.
    \halmos
\end{proof}

Next, we simplify the sufficient condition for majorization by $\wf(\calR_{\bell^*})$ from \Cref{lem:alt_maj_cond}.

\begin{observation}[Ostensible Worst-Case Closed Form]\label{obs:worst_case_wf_closed_form_alt_maj_cond}
    The allocation of \waterfill on an ostensible worst-case request sequence $\wh{\bell} \define \wf(\calR_{\bell^*})$ for any $\bell^*\in\R_{\inc}^n$ satisfies:
    \[
        \sum_{i\in [n]} \min\left(\wh{\bell}^{\uparrow}(k), \wh{\bell}(i)\right)
        = \bell^*([k])
    \]
\end{observation}

\begin{proof}{Proof of \Cref{obs:worst_case_wf_closed_form_alt_maj_cond}.}
    Fix an integer $k\in [n]$.
    Let $(\wh{\bell}_t)_{t\in [n]}$ be the intermediate load vectors of \waterfill on $\calR_{\bell^*}$.
    \Cref{lem:worst_case_wf_closed_form_induction} implies that the load of agent $i\in [n]$ after all $n$ requests is:
    \[
        \wh{\bell}(i) = \sum_{s \in [i]} \frac{\bell^*(s)}{n - s + 1}
    \]
    We use the above to simplify $\min\left(\wh{\bell}^{\uparrow}(k), \wh{\bell}(i)\right)$:
    \begin{align*}
        &\min\left(\sum_{s\in [k]} \frac{\bell^*(s)}{n - s + 1}, \sum_{s\in [i]} \frac{\bell^*(s)}{n - s + 1}\right) \\
        &= \sum_{s = 1}^{\min(i, k)} \frac{\bell^*(s)}{n - s + 1} \\
        &= \wh{\bell}_{k}(i)
    \end{align*}
    The last equality is a consequence of \Cref{lem:worst_case_wf_closed_form_induction}.
    Recall that the first $k$ requests bring $\bell^*([k])$ amount of resources.
    Summing over agents shows:
    \[
        \sum_{i\in [n]} \min\left(\wh{\bell}^{\uparrow}(k), \wh{\bell}(i)\right)
        = \sum_{i\in[n]} \wh{\bell}_k(i)
        = \bell^*([k])
        \halmos
    \]
\end{proof}

To provide intuition for \Cref{lem:worst_case_wf_closed_form_final} and \Cref{obs:worst_case_wf_closed_form_alt_maj_cond}, we provide an example of a load vector produced by \waterfill on an ostensible worst-case request sequence in \Cref{fig:wf_worst_case_histogram}.

\begin{figure}[htbp]
    \centering
    \begin{tikzpicture}[x=1.75cm, y=0.58cm]
        \def\w{0.34}
    
        \foreach \k/\y in {1/1, 2/3, 3/6, 4/12} {
            \draw[black!55, densely dashed, line width=0.6pt]
                (0.35, \y) -- (4.72, \y);
            \node[anchor=west, black!85] at (4.76, \y)
                {\footnotesize $\wh{\bell}^{\uparrow}(\k) = \y$};
        }
    
        \foreach \i in {1,2,3,4} {
            \draw[fill=req1, draw=black!75, line width=0.5pt]
                (\i-\w, 0) rectangle (\i+\w, 1);
            \node at (\i, 0.5) {\scriptsize $1$};
        }
    
        \foreach \i in {2,3,4} {
            \draw[fill=req2, draw=black!75, line width=0.5pt]
                (\i-\w, 1) rectangle (\i+\w, 3);
            \node at (\i, 2) {\footnotesize $2$};
        }
    
        \foreach \i in {3,4} {
            \draw[fill=req3, draw=black!75, line width=0.5pt]
                (\i-\w, 3) rectangle (\i+\w, 6);
            \node at (\i, 4.5) {\footnotesize $3$};
        }
    
        \draw[fill=req4, draw=black!75, line width=0.5pt]
            (4-\w, 6) rectangle (4+\w, 12);
        \node at (4, 9) {\footnotesize $6$};
    
        \draw[->, line width=0.7pt] (0.35, 0) -- (4.72, 0) node[right] {\small Agent};
        \draw[->, line width=0.7pt] (0.35, 0) -- (0.35, 13.2) node[above] {\small Load};
    
        \foreach \i in {1,2,3,4} {
            \draw[line width=0.6pt] (\i, 0) -- (\i, -0.22) node[below] {\small $\i$};
        }
    
        \foreach \y in {0,2,4,6,8,10,12} {
            \draw[line width=0.6pt] (0.35, \y) -- (0.27, \y) node[left] {\small $\y$};
        }
    
        \draw[draw=black!45, fill=white, rounded corners=2pt, line width=0.5pt]
            (0.55, 7.05) rectangle (2.85, 11.25);
        \node[anchor=west] at (0.66, 10.68) {\footnotesize\textbf{Online Node / Request}};
    
        \draw[fill=req1, draw=black!75, line width=0.45pt] (0.68, 9.65) rectangle (0.92, 10.12);
        \node[anchor=west] at (0.98, 9.88) {\footnotesize $R_1 = \Delta([1:4], 4)$};
    
        \draw[fill=req2, draw=black!75, line width=0.45pt] (0.68, 8.85) rectangle (0.92, 9.32);
        \node[anchor=west] at (0.98, 9.08) {\footnotesize $R_2 = \Delta([2:4], 6)$};
    
        \draw[fill=req3, draw=black!75, line width=0.45pt] (0.68, 8.05) rectangle (0.92, 8.52);
        \node[anchor=west] at (0.98, 8.28) {\footnotesize $R_3 = \Delta([3:4], 6)$};
    
        \draw[fill=req4, draw=black!75, line width=0.45pt] (0.68, 7.25) rectangle (0.92, 7.72);
        \node[anchor=west] at (0.98, 7.48) {\footnotesize $R_4 = \Delta([4:4], 6)$};
    \end{tikzpicture}
    \caption{The histogram depicts the loads $\wh{\bell} \define \wf(\mathcal{R}_{\ell^*}) = (1, 3, 6, 12)$ output by \waterfill on the ostensible worst-case request sequence $\mathcal{R}_{\ell^*}$ for $\ell^* = (4, 6, 6, 6)$.
    Histogram colors correspond to the request contributing the load: $R_1$ is \blue, $R_2$ is \green, $R_3$ is \orange, and $R_4$ is \red.
    Because allocations are irrevocable, each arriving request adds load atop prior rounds, stacking layers chronologically from request $R_1$ (\blue) to request $R_4$ (\red).
    Under nested compatibilities $[t:4]$, \waterfill splits $R_t$ uniformly across compatible agents as proven in \Cref{lem:worst_case_wf_closed_form_induction}.
    The dashed thresholds mark the $k^{\text{th}}$ smallest load $\ell^{\uparrow}(k)$ for each $k$.
    As concluded in \Cref{obs:worst_case_wf_closed_form_alt_maj_cond}, the total load below the threshold $\wh{\bell}^{\uparrow}(k)$ is exactly the quantity of the first $k$ requests $\bell^*([k])$.
    For instance, the area below the threshold $\wh{\bell}^{\uparrow}(2) = 3$ is \blue or \green.
    Requests $R_1$ and $R_2$ contributed these loads, so the total area is the cumulative quantity $\bell^*(1) + \bell^*(2)$.
    }
    \label{fig:wf_worst_case_histogram}
\end{figure}

%% file: sections/worst_case/counterfact_graph.tex
\subsubsection{Counterfactual Allocation Graphs}\label{subsec:worst_case:counterfact_graph}
We now relate the \waterfill allocation on round $t$ to a counterfactual allocation $\mbf{y}_t$ using transport plans defined on a bipartite graph.

\begin{definition}[Counterfactual Allocation Graph]
    Each request $R_t$ is associated with a counterfactual allocation graph.
    This is a node-weighted bipartite graph $G_t \define (U_t\cup V_t, E_t)$, parameterized by a counterfactual allocation $\mbf{y}_t\in R_t$.
    It has a set of $ n$ left nodes $U_t$, which is disjoint from the set of $n$ right nodes $V_t$.
    The left node $(i, t)\in U_t$ for $i\in [n]$ has weight $w(i,t)\define \mbf{x}_t(i)$ and right node $(j,t) \in V_t$ for $j\in [n]$ has weight $w(j,t)\define \mbf{y}_t(j)$.
    Finally, there is an edge in $E_t$ from left node $(i,t)$ to right node $(j,t)$ when:
    \[
       \bell_{t}(i) \le \bell_t(j) 
    \]
\end{definition}

In particular, we study transport plans on counterfactual allocation graphs.
\begin{definition}[Transport Plan]
    Let $G = (U\cup V, E)$ be a bipartite graph with node weights $w:U\cup V\to \R_{\ge 0}$.
    Assume the total weight of nodes is equal for the two classes: $\sum_{u\in U} w(u) = \sum_{v\in V} w(v)$.
    A transport plan $\lambda: E \to \R_{\ge 0}$ is an assignment of weights to edges such that the weight of a node is equal to the weight of its incident edges:
    \begin{align*}
        \forall u\in U, \quad\quad w(u)
        = \sum_{\substack{e\in E \\ u \text{ is an endpoint of } e}} \lambda(e) \\
        \forall v\in V, \quad\quad w(v)
        = \sum_{\substack{e\in E \\ v \text{ is an endpoint of } e}} \lambda(e)
    \end{align*}
    We say graph $G$ admits a transport plan if a feasible $\lambda$ exists.
\end{definition}

The next part of our proof establishes that every counterfactual allocation graph admits a transport plan, which we call a counterfactual transport plan.
We restrict to counterfactual transport plans when requests are scaled simplices, and extend our proof to polymatroid base polytopes in \Cref{lem:transport_plan_existence}.
In the proof for scaled simplices, we leverage \Cref{obs:pos_alloc_implies_low_load}, a well-known fact about \waterfill.
Namely, if \waterfill allocates a strictly positive quantity to a compatible agent on the $t^{\text{th}}$ request, then they must have the minimum load among compatible agents.
We defer the proof of this well-known fact to \Cref{app:subsubsec:deferred_proofs:mmo:counterfact_graph}.
\begin{observation}\label{obs:pos_alloc_implies_low_load}
    Fix an intermediate load vector $\bell_{t-1}\in \R_{\ge 0}^n$ and a scaled simplex request $R_t = \Delta(C_t, q_t)$ for non-empty compatibility $C_t\subseteq [n]$ and quantity $q_t\in \R_{\ge  0}$.
    The \waterfill allocation $\mbf{x}_t$ computed on load vector $\bell_{t-1}$ and request $\calR_t$ yields a load vector $\bell_t\define \bell_{t-1} + \mbf{x}_t$ satisfying the following:
    \[
        \text{If }x_t(i) > 0
        \text{ then }\bell_t(i) = \min_{j\in C_t} \bell_t(j)
    \]
\end{observation}

\begin{lemma}[Counterfactual Transport Plan Existence]\label{lem:transport_plan_existence_simplex}
    Fix a scaled simplex request $R_t = \Delta(C_t, q_t)$ with non-empty compatibilities $C_t\subseteq [n]$ and quantity $q_t\in \R_{\ge 0}$.
    The counterfactual allocation graph $G_t = (U_t \cup V_t, E_t)$ parameterized by $\mbf{y}_t\in R_t = \Delta(C_t, q_t)$ admits a feasible transport plan $\lambda_t: E_t\to \R_{\ge 0}$.
\end{lemma}

\begin{proof}{Proof of \Cref{lem:transport_plan_existence_simplex}.}
    The claim is tautological when $q_t = 0$, so we assume $q_t > 0$.
    We begin by showing that the left and right nodes in the counterfactual allocation graph $G_t$ with positive weight form a complete bipartite subgraph.
    Namely, there is an edge between every left node $(i,t)$ and right node $(j,t)$ with $w(i,t) > 0$ and $w(j,t) > 0$.
    Since the \waterfill allocation to agent $i$ is strictly positive $\mbf{x}_t(i) = w(i,t) > 0$, \Cref{obs:pos_alloc_implies_low_load} establishes that $i$ is a least loaded agent compatible with request $R_t$ after its processing.
    Consider a right node $(j,t)$ with positive weight $\mbf{y}_t(j) = w(j,t) > 0$.
    We must have $j\in C_t$ since $\mbf{y}_t\in R_t = \Delta(C_t, q_t)$ and $\mbf{y}_t(j) > 0$.
    Thus, since $i$ is a least loaded agent, we necessarily have:
    \begin{align*}
        \bell_t(j)
        &= \mbf{x}_t(j) + \bell_{t-1}(j) \\
        &\ge \min_{k\in C_t} \mbf{x}_t(k) + \bell_{t-1}(k) \\
        &= \bell_t(i)
    \end{align*}
    This inequality implies there is an edge between the left node $(i,t)$ and the right node $(j,t)$.

    Since the nodes with positive weight form a complete bipartite subgraph, a proportional transport plan $\lambda_t: E_t\to \R_{\ge 0}$ is feasible.
    We set the weight on the edge $e\in E$ from $(i,t)$ to $(j,t)$ to be proportional to the product of its endpoints' weights:
    \[
        \lambda_t(e)
        = \frac{w(i,t) \cdot w(j,t)}{q_t}
    \]
    Direct calculation shows that this transport plan is feasible.
    \halmos
\end{proof}

%% file: sections/worst_case/meta_graph.tex
\subsubsection{The Global Counterfactual allocation Graph and Global Transport Plan}\label{subsec:worst_case:meta_graph}
We relate the \waterfill allocation and a counterfactual allocation $\mbf{y}_t$ in each round.
In this section, we take $\mbf{y}_t$ to be the optimal allocations in hindsight, $\bell^*\sim\sum_{t} \mbf{y}_t$, and consider the union of counterfactual allocation graphs on $\mbf{y}_t$ for each round.
We call this larger bipartite graph the \emph{global counterfactual allocation graph}.
Since each round's counterfactual allocation graph admits a transport plan, the global graph also admits a transport plan, which we call the \emph{global transport plan}.
We use this global transport plan and a specialization of the max-flow min-cut theorem to characterize the \waterfill allocation $\wf(\calR)$ relative to $\bell^*$.

We now present the relevant variant of the max-flow min-cut theorem.
This form is a bipartite specialization of Gale's Demand theorem \citep{Gale1987demand}. 
For a bipartite graph $G = (U\cup V, E)$ and a subset of right nodes $V'\subseteq V$, we denote the left nodes neighboring some node in $V'$ as $N(V')\subseteq U$.

\begin{theorem}[Gale's Demand Theorem]\label{thm:gales_demand}
    A bipartite graph $G \define (U\cup V, E)$ with non-negative node weights $w$ satisfying $\sum_{u\in U}w(u) = \sum_{v\in V} w(v)$ admits a transport plan if and only if every subset of right nodes $V' \subseteq V$ satisfies:
    \begin{align}\label{eq:gales_demand:1}
        \sum_{v\in V'} w(v) \le \sum_{u\in N(V')} w(u)
    \end{align}
\end{theorem}

In the following \Cref{lem:global_transport_condition}, we use round-level counterfactual allocation graphs and transport plans to analyze the \waterfill allocation $\wf(\calR)$ relative to its hindsight optimal load vector $\opt(\calR)\sim \bell^*$.
This lemma assumes that the counterfactual allocation graph defined for each request in the sequence $\calR$ admits a feasible counterfactual allocation plan $\lambda_t$.
\Cref{lem:transport_plan_existence_simplex} establishes this fact when requests are scaled simplices, and \Cref{lem:transport_plan_existence} in \Cref{app:subsubsec:deferred_proofs:mmo:counterfact_graph} handles the more general case of polymatroid base polytope requests. 

\begin{lemma}[Feasible Water-Filling Allocations]\label{lem:global_transport_condition}
    For a request sequence $\calR$ with $\opt(R)\sim\bell^*\in \R_{\inc}^n$, the \waterfill allocation $\bell\define \wf(\calR)$ satisfies the following for all $k\in [n]$:
    \[
        \sum_{i\in [n]} \min(\bell^{\uparrow}(k), \bell(i)) \ge \bell^*([k])
    \]
\end{lemma}

\begin{proof}{Proof of \Cref{lem:global_transport_condition}.}
    Fix an integer $k\in [n]$.
    Since $\bell^*$ is feasible on $\calR = (R_t)_{t\in[m]}$ up to permutation, there are counterfactual allocations $(\mbf{y}_t)_{t\in [m]}$ that satisfy $\mbf{y}_t\in R_t$ and $\bell^*\sim \sum_{t\in [m]}  \mbf{y}_t$.
    For each $t$, define $G_t \define (U_t\cup V_t, E_t)$ with node weights $w$ to be the counterfactual allocation graph on $\mbf{y}_t$.
    We define the global counterfactual allocation graph $G \define (U\cup V, E)$ to be the disjoint union of all counterfactual allocation graphs; it has left nodes $U \define \bigcup_{t} U_t$, right nodes $V \define \bigcup_{t} V_t$, and edges $E \define \bigcup_{t} E_t$.
    Nodes in the meta graph retain their weight from their respective counterfactual allocation graph.
    
    By \Cref{lem:transport_plan_existence_simplex,lem:transport_plan_existence}, each counterfactual graph $G_t$ admits a transport plan $\lambda_t$.
    The transport plan inherited by $G$ is $\lambda: E\to \R_{\ge 0}$, where $\lambda(e) = \lambda_t(e)$ for $e\in E_t$.
    Since each $\lambda_t$ is a feasible transport plan on a distinct subgraph of the global counterfactual allocation graph, the inherited
    transport plan $\lambda$ is a feasible transport plan on the meta graph $G$.
    Because $G$ admits a transport plan, Gale's Demand Theorem implies the inequality \ref{eq:gales_demand:1} on graph $G$ for any subset of right nodes $V'\subseteq V$.
    Define $L_k\in \argmin_{L\subseteq [n]: |L| = k} \bell(L)$ to be a set of $k$ agents with smallest total load on $\bell$.
    Consider the set of right nodes $V' = \{(j, t)\mid j\in L_k\} \subseteq V$ associated with agents in $L_k$.
    The vector $\bell^*\in \R_{\inc}^n$ is sorted with $\bell^*\sim\sum_t \mbf{y}_t$, so the weight of nodes in $V'$ is at least $\bell^*([k])$:
    \begin{align}\label{eq:global_graph:1}
        \bell^*([k])
        \le \sum_{t=1}^{m} \mbf{y}_t(L_k)
        = \sum_{v \in V'} w(v)
    \end{align}
    If $(i,t)\in U$ is adjacent to some $(j,t)\in V'$, then by edge definitions, the non-negativity of allocations, and $j\in L_k$, we have:
    \[
        \bell_t(i) \le \bell_t(j) \le \bell(j) \le \bell^{\uparrow}(k)
    \]
    Thus, \Cref{eq:gales_demand:1} gives:
    \begin{align*}
        \sum_{v\in V'} w(v) 
        &\le \sum_{u\in N(V')} w(u) \\
        &\le \sum_{\substack{(i, t)\in U \\ \bell_{t}(i) \le \bell^{\uparrow}(k)}} \mbf{x}_t(i) \\
        &= \sum_{i\in [n]} \left(\sum_{\substack{t\in [m] \\ \bell_t(i) \le \bell^{\uparrow}(k)}} \mbf{x}_t(i)\right) \\
        &\le \sum_{i\in [n]} \min(\bell^{\uparrow}(k), \bell(i))
    \end{align*}
    The last inequality is by $\sum_{s\le t} \mbf{x}_t(i) = \bell_t(i)$, $\bell_{m}(i) = \bell(i)$, and the non-negativity of $\mbf{x}_t(i)$.
    Combining the above inequality with \Cref{eq:global_graph:1} yields the claimed inequality $\bell^*([k]) \le \sum_{i\in [n]} \min(\bell^{\uparrow}(k), \bell(i))$ for arbitrary $k\in [n]$.
    \halmos
\end{proof}

%% file: sections/worst_case/completing_proof.tex
\subsubsection{Completing the Proof}\label{subsec:worst_case:complete_proof}
We complete the proof of \Cref{thm:worst_case}: $(\wf,\calR)\preceq (\wf, \calR_{\bell^*})$ for any request sequence $\calR$ with $\opt(\calR)\sim\bell^*\in\R_{\inc}^n$.
Recall the definitions $\bell\define\wf(\calR)$ and $\wh{\bell}\define \wf(\calR_{\bell^*})$.
\begin{proof}{Proof of \Cref{thm:worst_case}.}
    Direct applications of \Cref{obs:worst_case_wf_closed_form_alt_maj_cond} and \Cref{lem:global_transport_condition} give:
    \begin{align*}
        \sum_{i\in [n]}\min(\bell^{\uparrow}(k), \bell(i))
        &\ge \bell^*([k]) \\
        &= \sum_{i\in [n]} \min\left(\wh{\bell}^{\uparrow}(k), \wh{\bell}(i)\right) \nonumber 
    \end{align*}
    This inequality is sufficient for majorization by \Cref{lem:alt_maj_cond}.
    Thus, we have $\wf(\calR_{\bell^*}) = \wh{\bell}\succeq \bell = \wf(\calR)$ as claimed.
    Additionally, \Cref{obs:worst_case_hindsight_load} shows $\opt(\calR)\sim \bell^* = \opt(\calR_{\bell^*})$.
    We conclude the claim:
    \[
        (\wf, \calR) \trianglelefteq (\wf, \calR_{\bell^*})
        \halmos
    \]
\end{proof}

%% file: sections/wf_vs_alt/start.tex
\subsection{Water-Filling vs. Alternatives}\label{sec:wf_vs_alt}
We now show that \waterfill is more equitable than any alternative deterministic algorithm $\wb{\alg}$ on nested request sequences (\Cref{thm:wf_vs_alt}).
Specifically, for a nested request sequence $\calR$, we show that there is another request sequence $\wb{\calR}$ which satisfies:
\[
    (\wf, \calR) \trianglelefteq (\wb{\alg}, \wb{\calR})
\]
The request sequence $\wb{\calR}$ we design is equivalent to $\calR$ up to relabeling of the agents.
This relabeling is designed so that agents with low load under algorithm $\wb{\alg}$ are incompatible with future requests in $\wb{\calR}$.
This process is formalized in \Cref{alg:wf_vs_alt:relabel}.
\begin{algorithm}[htbp]\label{alg:wv_vs_alt:relabel}
\caption{Nested Relabeling}
\label{alg:wf_vs_alt:relabel}
\begin{algorithmic}[1]
\Require A nested request sequence $\calR = (R_1,\dots, R_m)$ and deterministic algorithm $\alg$.
\Ensure A nested request sequence $\wb{\calR} = (\wb{R}_1,\dots, \wb{R}_m)$ with $(\wf, \calR) \trianglelefteq (\alg, \wb{\calR})$.

\State Each request $R_t = \Delta(C_t, q_t)$ is a scaled simplex for all requests in $\calR = (R_1,\dots, R_m)$.

\State Initialize the load vector $\wb{\bell}_0 \gets 0$ and compatibility set $\wb{C}_0 = [n]$.
\For{$t = 1,\dots, m$}
    \State Compute a set $\wb{C}_t \in \argmax_{C\subseteq \wb{C}_{t-1}: |C| = |C_t|} \wb{\bell}_{t-1}(C)$, breaking ties arbitrarily.
    \State Define request $\wb{R}_t \gets \Delta(\wb{C}_t, q_t)$.
    \State Compute the online allocation $\wb{x}_t\in \wb{R}_t$ produced by $\alg$ on request $\wb{R}_t$.
    \State Update the load vector $\wb{\bell}_t \gets \wb{\bell}_{t-1} + \wb{\mbf{x}}_t$
\EndFor

\State \Return request sequence $\wb{\calR} \gets (\wb{R}_1, \dots, \wb{R}_m)$.
\end{algorithmic}
\end{algorithm}

Our proof crucially relies on \Cref{lem:maj_pres}, which shows that relabeling agents in $\wb{\calR}$ so that low-load agents are incompatible with future requests maintains that the intermediate load vectors produced by \waterfill on $\calR$ are lower in the majorization order than those of $\wb{\alg}$ on $\wb{\calR}$.
To remain brief, the formal proof of \Cref{lem:maj_pres} is provided in \Cref{app:subsubsec:deferred_proofs:mmo:wf_vs_alt}, since it is greatly simplified with the support of additional background about majorization and the \waterfill algorithm.

\begin{lemma}[Majorization Preservation]\label{lem:maj_pres}
    Consider load vectors $\bell, \wb{\bell}\in \R_{\ge 0}^n$ with $\bell\preceq \wb{\bell}$, an integer $k \in [n]$, and a quantity $q\in\R_{\ge 0}$.
    Let $C$ be an arbitrary set of $k$ agents (i.e. $|C| = k$) and define $\wb{C}\in \argmax_{\wb{C}: |\wb{C}| = k} \wb{\bell}(\wb{C})$ to be the set of $k$ agents with greatest load in $\wb{\bell}$, breaking ties arbitrarily.
    Finally, let $\mbf{x}\in \Delta(C, q)$ be the \waterfill allocation when processing request $\Delta(C, q)$ on load vector $\bell$.
    This \waterfill allocation satisfies:
    \[
        \mbf{x} + \bell \preceq \wb{\mbf{x}} + \wb{\bell},\quad\forall\wb{\mbf{x}}\in \Delta(\wb{C},q)
    \]
\end{lemma}

Using \Cref{lem:maj_pres} in an inductive argument, we can show that the intermediate load vectors produced by $\wf$ on $\calR$ are majorized by those of $\wb{\alg}$ on $\wb{\calR}$.
This establishes \Cref{thm:wf_vs_alt}.

\begin{proof}{Proof of \Cref{thm:wf_vs_alt}.}
    We argue that for any nested request sequence $\calR$ and alternative algorithm $\alg$ used as input to \Cref{alg:wf_vs_alt:relabel}, the recovered output $\wb{\calR}$ satisfies:
    \[
        (\wf, \calR) \trianglelefteq (\alg, \wb{\calR})
    \]
    First, observe that $\calR$ and $\wb{\calR}$ are equivalent up to relabeling of the agents.
    Thus, $\wb{\calR}$ is a nested sequence like $\calR$ and we have $\opt(\calR)\sim \opt(\wb{\calR})$.
    The proof is completed by showing $\wf(\calR)\preceq \alg(\wb{\calR})$.
    
    Let $\mbf{x}_1,\dots, \mbf{x}_m$ and $\wb{\mbf{x}}_1,\dots, \wb{\mbf{x}}_m$ be the allocations made by \waterfill on $\calR$ and $\alg$ on $\wb{\calR}$, respectively.
    Further, define the load vectors $\bell_t \define \sum_{s=1}^{t} \mbf{x}_s$ and $\wb{\bell}_t \define \sum_{s=1}^{t} \wb{\mbf{x}}_s$ for all $t\in[0:m]$.
    For induction, we assume that $\bell_t \preceq \wb{\bell}_t$ and that the loads in $\wb{C}_t$ dominate those outside $\wb{C}_t$:
    \[
        \min_{i\in \wb{C}_t} \wb{\bell}_t(i) \ge \max_{j\notin \wb{C}_t} \wb{\bell}_t(j)
    \]
    We take the maximum over the empty set to be $-\infty$.
    Initially, these assumptions are true since $\bell_0 = \wb{\bell}_0 = 0$ by construction.

    Consider the claim for $t+1$.
    By induction we have $\bell_t\preceq \wb{\bell}_t$.
    The allocation $\mbf{x}_{t+1}$ was produced by \waterfill on request $R_{t+1} = \Delta(C_{t+1}, q_{t+1})$.
    On the other hand, $\wb{\mbf{x}}_{t+1}$ is an arbitrary allocation feasible in request $\Delta(\wb{C}_{t+1}, q_{t+1})$, where $\wb{C}_{t+1}\subseteq \wb{C}_{t}$ is a set of $k$ agents with greatest load in vector $\wb{\bell}_t$.
    By our inductive assumption, the loads in $\wb{C}_t$ are weakly greater than those not in $\wb{C}_t$.
    Thus, the set $\wb{C}_{t+1}$ contains the $k$ highest loaded agents and we can apply \Cref{lem:maj_pres}, to establish one of the inductive claims for $t+1$:
    \[
        \bell_{t+1} = \bell_{t} + \mbf{x}_{t+1} \preceq \wb{\bell}_t + \wb{\mbf{x}}_{t+1} = \wb{\bell}_{t+1}
    \]
    Since $\wb{C}_{t+1}$ contains the $k$ agents with highest load, the second inductive claim holds trivially.
    Finally, considering $t=m$ completes the proof of \Cref{thm:wf_vs_alt}.
    Namely, we have:
    \[
        \wf(\calR) = \bell_m \preceq \wb{\bell}_m = \alg(\wb{\calR})
        \halmos
    \]
\end{proof}

\subsection{Majorization Minimax Optimality}
We complete the proof that \waterfill is \mmo (\Cref{thm:wf_mmo}) and show that this property implies minimax optimality under any \mmo-consistent payoff (\Cref{cor:minimax_opt}).
\begin{proof}{Proof of \Cref{thm:wf_mmo}.}
    Fix a request sequence $\calR$ and a deterministic alternative algorithm $\wb{\alg}$.
    Assume that $\calR$ admits the hindsight solution $\opt(\calR)\sim \bell^*\in\R_{\inc}^n$.
    By \Cref{thm:worst_case}, \waterfill produces a less equitable outcome under request sequence $\calR_{\bell^*}$ than $\calR$.
    Further, since $\calR_{\bell^*}$ is nested, there is a third request sequence $\wb{\calR}$ which certifies that \waterfill is \mmo:
    \[
        (\wf, \calR) \trianglelefteq (\wf, \calR_{\bell^*}) \trianglelefteq (\wb{\alg}, \wb{\calR})
        \halmos
    \]
\end{proof}

\begin{proof}{Proof of \Cref{cor:minimax_opt}.}
    Consider any \mmo-consistent payoff $\phi$ and load vector $\bell^*\in\R_{\inc}^n$.
    Since \waterfill is \mmo (\Cref{thm:wf_mmo}), all $\wb{\alg}$ and $\calR$ admit a request sequence $\Gamma(\wb{\alg}, \calR)$ parameterized by $\wb{\alg}$ and $\calR$ that satisfies:
    \[
        (\wf, \calR) \trianglelefteq (\wb{\alg}, \Gamma(\wb{\alg}, \calR))
    \]
    The payoff $\phi$ is \mmo-consistent, so we have:
    \begin{align*}
        \inf_{\calR: \opt(\calR)\sim \bell^*} \phi(\wf, \calR)
        &\ge \inf_{\calR: \opt(\calR)\sim\bell^*} \phi(\wb{\alg}, \Gamma(\wb{\alg}, \calR)) \\
        &\ge \inf_{\calR:\opt(\calR)\sim \bell^*} \phi(\wb{\alg}, \calR)
        \halmos
    \end{align*}
\end{proof}

%% file: sections/random_alts/start.tex
\section{Randomized Alternative Algorithms}
In this section, we extend our universal optimality guarantees to the consideration of randomized alternative algorithms $\wb{\alg}$.
First, in \Cref{obs:rand_to_det} we argue that every randomized algorithm admits a deterministic equivalent $\wb{\alg}$ that behaves like its expectation.
This is a consequence of the convexity of our allocation constraints.
Second, we use \Cref{obs:rand_to_det} to establish that \waterfill is universally optimal (\Cref{cor:rand_minimax_opt}) for \mmo-consistent and concave payoffs.

\begin{proof}{Proof of \Cref{obs:rand_to_det}.}
    Let $\calR = (R_1,\dots, R_m)$ be a request sequence and fix a randomized algorithm $\wb{\alg}$.
    On observing the prefix $(R_1,\dots, R_t)$, the deterministic equivalent $\E\wb{\alg}$ plays $\mbf{x}_t\define \E[\mbf{X}_t]$, where $\mbf{X}_t$ is the round $t$ allocation of $\wb{\alg}$ on that prefix.
    The expectation is over the randomness of $\wb{\alg}$.
    Since $\mbf{X}_t\in R_t$ almost surely and the request $R_t$ is convex and compact, we have $\mbf{x}_t \in R_t$.
    Linearity of expectation gives:
    \[
        (\E\wb{\alg})(\calR) = \sum_{t=1}^{m} \mbf{x}_t
        = \sum_{t=1}^{m} \E[\mbf{X}_t]
        = \E[\wb{\alg}(\calR)]
        \halmos
    \]
\end{proof}
For a concave payoff, the deterministic equivalent earns at least the expected payoff of the randomized algorithm on each fixed request sequence.
\Cref{cor:rand_minimax_opt} follows by applying the deterministic minimax guarantee to this deterministic equivalent of a randomized algorithm.

\begin{proof}{Proof of \Cref{cor:rand_minimax_opt}.}
    Fix an \mmo-consistent and concave payoff $\phi$.
    We argue that \waterfill yields a better worst-case expected payoff than any possibly randomized alternative algorithm $\wb{\alg}$.
    \Cref{obs:rand_to_det} shows that the alternative algorithm $\wb{\alg}$ admits a deterministic equivalent $\E\wb{\alg}$.
    By \Cref{cor:minimax_opt}, \waterfill yields a worst-case payoff at least as large as that of $\E\wb{\alg}$ and concavity extends this to the worst-case expected payoff of $\wb{\alg}$:
    \begin{align*}
        \inf_{\calR:\opt(\calR)\sim\bell^*} \phi(\wf, \calR)
        &\ge \inf_{\calR:\opt(\calR)\sim\bell^*} \phi(\E\wb{\alg}, \calR) \\
        &\ge \inf_{\calR: \opt(\calR)\sim\bell^*} \E[\phi(\wb{\alg}, \calR)]
        \halmos
    \end{align*}
\end{proof}

%% file: sections/comp_ratios/start.tex
\section{Competitive Ratios}\label{sec:comp_ratios}
We characterize the minimax optimal competitive ratios for symmetric concave objectives.
First, we establish a closed form solution for the \waterfill load vector on the family of worst-case nested request sequences $\calR_{\bell^*}$.

\begin{proof}{Proof of \Cref{lem:worst_case_wf_closed_form_final}.}
    Fix a hindsight load vector $\bell^*\in \R_{\inc}^n$.
    We show that $\wh{\bell}\define \wf(\calR_{\bell^*}) = H\bell^*$, where $H\in \R_{\ge 0}^{n\times n}$ is the Harmonic matrix with $H(i,j) = \1{i \ge j} / (n - j + 1)$.
    \Cref{lem:worst_case_wf_closed_form_induction} gives the closed form solution:
    \[
        \wh{\bell}(i) = \sum_{s=1}^{i} \frac{\bell^*(s)}{n - s + 1}
    \]
    Writing the sum in matrix form proves the claim $\wf(\calR_{\bell^*}) = \wh{\bell} = H\bell^*$.
    \halmos
\end{proof}

Using our simplification of \waterfill on its worst-case instance, we can use the fact that \waterfill is minimax optimal (\Cref{cor:rand_minimax_opt}) to simplify minimax optimal competitive ratios to an easy-to-state non-convex optimization problem.

\begin{proof}{Proof of \Cref{cor:minimax_comp_ratio}.}
    To simplify the form of the minimax optimal competitive ratios, we apply a sequence of our results.
    We leave a description of each step below.
    \begin{align}
        &\sup_{\alg} \inf_{\calR} \E\left[\textsc{CR-Payoff}_f(\alg,\calR)\right]
        \nonumber \\
        &=\sup_{\alg} \inf_{\bell^*\in\R_{\inc}^n} \left(\inf_{\calR:\opt(\calR)\sim\bell^*} \E\left[\frac{f(\alg(\calR))}{f(\opt(\calR))}\right]\right)
        \label{eq:minmax_cr:1} \\
        &= \inf_{\bell^*\in\R_{\inc}^n}\left(\inf_{\calR: \opt(\calR)\sim\bell^*} \E\left[\frac{f(\wf(\calR))}{f(\opt(\calR))}\right]\right)
        \label{eq:minmax_cr:2} \\
        &= \inf_{\bell^*\in \R_{\inc}^n} \left(\frac{f(H\bell^*)}{f(\bell^*)}\right)
        \label{eq:minmax_cr:3}
    \end{align}
    The first equality (\ref{eq:minmax_cr:1}) is a result of splitting the infimum over request sequences into an infimum over hindsight optimal load vectors and request sequences consistent with that hindsight load vector.
    We also expand out the definition of $\textsc{CR-Payoff}_f$.
    The second equality (\ref{eq:minmax_cr:2}) is implied by \Cref{cor:rand_minimax_opt}, which established that \waterfill maximizes the competitive ratio since it is \mmo-consistent and concave.
    Finally, the last equality (\ref{eq:minmax_cr:3}) uses the fact that, for a fixed hindsight solution $\bell^*$, the request sequence $\calR_{\bell^*}$ is the worst-case for \waterfill (\Cref{thm:worst_case}) and that the \waterfill allocation on this sequence is $H\bell^*$ (\Cref{lem:worst_case_wf_closed_form_final}).
    \halmos
\end{proof}

Because the simplified minimax-optimal competitive ratio (\Cref{eq:minmax_cr:3}) involves non-convex optimization, further simplification may require case-by-case analysis.
To briefly illustrate the usefulness of our minimax-optimal competitive ratio simplification, we prove that any symmetric concave objective $f$ that is increasing in its arguments will have a minimax-optimal competitive ratio of at least $1/n$.
In \Cref{app:subsec:deferred_proofs:comp_ratios}, we compute a closed-form solution for notable objectives.

\begin{observation}\label{obs:comp_ratio_lower_bound}
    Let $f:\R_{\ge 0}^{n}\to \R_{\ge 0}$ be a symmetric and concave function that is non-decreasing in its arguments.
    In the resource allocation game with $n$ agents, when the algorithm designer may employ randomized algorithms $\alg$, we have:
    \[
        \sup_{\alg} \inf_{\calR} \E\left[\textsc{CR-Payoff}_f(\alg, \calR)\right]
        \ge \frac{1}{n}
    \]
\end{observation}

\begin{proof}{Proof of \Cref{obs:comp_ratio_lower_bound}.}
    By \Cref{cor:minimax_comp_ratio}, it suffices to show that $f(H\bell^*) \ge \frac{1}{n} f(\bell^*)$ for any hindsight load vector $\bell^*\in \R_{\inc}^n$.
    We find a lower bound on each element of $H\bell^*$:
    \[
        (H\bell^*)(i)
        = \sum_{j=1}^{i} \frac{\bell^*(j)}{n - j + 1}
        \ge \frac{\bell^*(i)}{n}
    \]
    Using the concavity of $f$ and the fact that it is non-decreasing in its elements, we complete the proof:
    \begin{align*}
        f(H\bell^*)
        &\ge f\left(\frac{1}{n}\bell^*\right) \\
        &\ge \frac{1}{n} f(\bell^*) + \left(1 - \frac{1}{n}\right) f(\mbf{0}) \\
        &\ge \frac{1}{n} f(\bell^*)
        \halmos
    \end{align*}
\end{proof}

%% file: appendix/additional_prelim/start.tex
\section{Additional Preliminaries}
This section provides additional background on majorization, polymatroids, the generalized \waterfill algorithm, and \mmo-consistent payoffs.

%% file: appendix/additional_prelim/majorization.tex
\subsection{Majorization}\label{app:subsec:additional_prelim:maj}
In this section, we provide some equivalent characterizations that will be useful for completing deferred proofs.
We also provide more examples of Schur-concave functions and introduce the class of Schur-convex functions.
All claims are from \citet{arnold1987majorization,marshall2011majorization}.
\begin{observation}
    For vectors $\mbf{x}, \mbf{y}\in \R_{\ge 0}^n$ with $\mbf{x}([n]) = \mbf{y}([n])$, the following are equivalent to $\mbf{x} \preceq \mbf{y}$.
    \begin{itemize}
        \item Hardy, Littlewood, and Pólya: $\mbf{x} = A\mbf{y}$ for some doubly stochastic matrix $A$.
        \item Karamata's inequality: $\sum_{i\in [n]} \gamma(\mbf{x}(i)) \le \sum_{i\in [n]} \gamma(\mbf{y}(i))$ for all convex functions $\gamma:\R_{\ge 0}\to \R$.
        \item Threshold inequalities: $\sum_{i\in [n]} \min(\lambda, \mbf{x}(i)) \ge \sum_{i\in [n]} \min(\lambda, \mbf{y}(i))$ for all thresholds $\lambda \in \R_{\ge 0}$.
        \item Cumulative increasing sums: $\mbf{x}^{\uparrow}([k]) \ge \mbf{y}^{\uparrow}([k])$ for all $k\in [n]$.
    \end{itemize}
\end{observation}

Majorization is intimately related to Robin-Hood Transfers, or the transfer of mass from a highly loaded element to a less loaded element.
Robin-Hood Transfers are conducive to the exchange properties of polymatroids, as they both involve the exchange of mass from one element to another.
We use the following sufficient condition for majorization using a single Robin-Hood Transfer.
Notably, we use $\chi_i\in \{0, 1\}^n$ to denote the $i^{\text{th}}$ standard basis vector.
\begin{observation}
    Fix a vector $\mbf{x}\in \R_{\ge 0}^n$.
    A Robin-Hood Transfer is defined by indices $i,j\in [n]$ and a scalar $\varepsilon \in \R_{ > 0}$ satisfying:
    \[
        \mbf{x}(i) > \mbf{x}(j)
        \quad\text{and}\quad
        \varepsilon \le \frac{\mbf{x}(i) - \mbf{x}(j)}{2}
    \]
    The Robin-Hood Transfer produces the vector $\mbf{x} + \varepsilon( - \chi_i + \chi_j)$, which satisfies:
    \[
        \mbf{x} + \varepsilon(- \chi_i + \chi_j)\prec\mbf{x}
    \]
    where $\mbf{x} \prec \mbf{y}$ means that $\mbf{x}$ is strictly more equitable than $\mbf{y}$ in a majorization sense: $\mbf{x}\preceq \mbf{y}$ and $\mbf{x}\nsim \mbf{y}$.
\end{observation}

Majorization is consistent with many equity-promoting objectives.
In \Cref{def:schur_concave}, we introduce Schur-concave objectives as natural equity-measuring objectives we seek to maximize.
On the other hand, the class of Schur-convex functions includes many inequity-measuring objectives that we may want to minimize.
\begin{definition}
    A function $g:\R^{n}_{\ge 0} \to \R_{\ge 0}$ is Schur-convex if $\mbf{x}\preceq \mbf{y}$ implies $g(\mbf{x}) \le g(\mbf{y})$.
\end{definition}

There are numerous examples of Schur-concave and Schur-convex objectives.
We sample a few notable objectives from these classes.

\begin{observation}
    The described functions take as input the vector $\mbf{x}\in \R_{\ge 0}^n$ with $\mbf{x}(i) > 0$ for some $i\in [n]$.
    As a shorthand, we define the average element $\mu = \frac{1}{n} \sum_{i\in [n]} \mbf{x}(i)$, and the normalized vector $\mbf{p} = \mbf{x}/\mbf{x}([n])$.
    We also take $\mathscr{f}:\R_{\ge 0}\to \R_{\ge 0}$ to be an arbitrary non-decreasing concave function and $\mathscr{g}:\R_{\ge 0}\to \R_{\ge 0}$ to be a non-decreasing convex function.
    \newline
    \begin{minipage}[t]{0.48\textwidth}
        \textbf{Schur-concave functions}
        \begin{itemize}
            \item Egalitarian Welfare: $\min_{i\in [n]} \mbf{x}(i)$
            \item Nash Social Welfare: $\prod_{i\in [n]} \mbf{x}(i)^{1/n}$
            \item $\alpha$-Tsallis entropy: see \Cref{obs:comp_ratio_entropy}
            \item Power-mean: $(\frac{1}{n}\sum_{i\in [n]} \mbf{x}(i)^p)^{1/p}, p\le 1$
            \item $b$-Matching: $\sum_{i\in [n]} \min(b, \mbf{x}(i))$ for $b > 0$
            \item Separable concave: $\sum_{i\in [n]} \mathscr{f}(\mbf{x}(i))$
            \item Symmetric and concave objectives
        \end{itemize}
    \end{minipage}\hfill
    \begin{minipage}[t]{0.48\textwidth}
        \textbf{Schur-convex functions}
        \begin{itemize}
            \item Makespan: $\max_{i\in [n]} \mbf{x}(i)$
            \item $\ell_{p}$-norms: $(\sum_{i\in [n]} \mbf{x}(i)^p)^{1/p}$ for $p\ge 1$
            \item Variance: $\frac{1}{n}\sum_{i\in [n]} (\mbf{x}(i) - \mu)^2$
            \item Gini index: $\frac{1}{2\mu n^2} \sum_{i,j\in[n]}|\mbf{x}(i) - \mbf{x}(j)|$
            \item $b$-Surplus: $\sum_{i\in [n]} \max(b, \mbf{x}(i))$ for $b>0$
            \item Separable convex: $\sum_{i\in [n]} \mathscr{g}(\mbf{x}(i))$
            \item Symmetric and convex objectives
        \end{itemize}
        \vspace{12pt}
    \end{minipage}
    
    We assume that entropy for $\mbf{x} = \mbf{0}$ is defined to be $0$ for convenience.
\end{observation}

%% file: appendix/additional_prelim/polymatroids.tex
\subsection{Polymatroids}\label{subsec:game:constraint}
We consider problems in which feasible allocations are the bases of a polymatroid.
Informally, the amount of resources that can be allocated to a subset of agents under such constraints is monotonic and abides by decreasing marginal returns.

\begin{definition}[Polymatroids and their Bases]
    A polymatroid $P\subseteq \R_{\ge 0}^n$ is defined by a rank function $r:2^{[n]}\to \R_{\ge 0}$.
    The rank function must be:
    \begin{itemize}
        \item Normalized: $r(\emptyset) = 0$
        \item Monotone: $r(A) \le r(B)$ for all $A\subseteq B\subseteq [n]$
        \item Submodular: $r(A) + r(B) \ge r(A\cup B) + r(A\cap B)$ for all $A,B\subseteq [n]$
    \end{itemize}
    A vector $\mbf{x}\in \R_{\ge 0}^n$ is said to be independent in the polymatroid $\mbf{x}\in P$ when the rank function dominates it: $\mbf{x}(A) \le r(A)$ for all $A\subseteq [n]$.
    An independent vector $\mbf{x}\in P$ is a basis if it is maximal: $\mbf{x}([n]) = r([n])$.
    The base polytope of $P$, which is the set of its bases, is denoted as $\calB(P)$.
\end{definition}

Throughout the text, we assume that polymatroids and their base polytopes are represented via value oracle access to the rank functions.
Namely, for a polymatroid $P$ with rank function $r$, we can query the value oracle with a subset $A\subseteq [n]$, and it will return the value of the rank function $r(A)$.

\subsubsection{Properties of Polymatroids}
We provide several properties of polymatroids.
We omit the proofs of \Cref{obs:polymatroid_convexity,obs:minkowski_closure,obs:polymatroid_least_maj,obs:tight_sets} as they are fundamental properties of polymatroids provided in \citet{fujishige2005submodular}.
Several other works also contributed to \Cref{obs:polymatroid_least_maj}, including \citet{dutta1989concept,fujishige1980lexicographic,tamir1995least}.

\begin{observation}[Convexity]\label{obs:polymatroid_convexity}
    The base polytope $\calB(P)$ of polymatroid $P$ is a convex set.
\end{observation}

\begin{observation}[Minkowski Sum Closure]\label{obs:minkowski_closure}
    Polymatroids and their base polytopes are closed under Minkowski sums.
    For polymatroids $P_1, P_2\in \R_{\ge 0}^n$ with rank function $r_1, r_2$, the sum $P_1 + P_2$ is a polymatroid with rank function $r_1 + r_2$ and we have:
    \[
        \calB(P_1) + \calB(P_2) = \calB(P_1 + P_2)
    \]
\end{observation}

\begin{observation}[Least Majorized Basis]\label{obs:polymatroid_least_maj}
    For a polymatroid $P$ with rank function $r$, its base polytope $\calB(P)$ admits a unique least majorized element.
    Further, this element can be computed in time $O(\poly(n))$ with $O(\poly(n))$ queries to the value oracle of $r$.
\end{observation}

\begin{observation}[Tight Sets]\label{obs:tight_sets}
    Fix a polymatroid $P$ with rank function $r$ and select a basis $\mbf{x}\in \calB(P)$.
    Consider tight sets $A,B\subseteq [n]$ that satisfy: $\mbf{x}(A) = r(A)$ and $\mbf{x}(B) = r(B)$.
    Then $A\cap B$ and $A\cup B$ are also tight sets:
    \[
        \mbf{x}(A\cap B) = r(A\cap B)
        \text{ and }
        \mbf{x}(A\cup B) = r(A\cup B)
    \]
\end{observation}

In the following exchangeability lemma, we take $\chi_i\in \{0,1\}^n$ to be the $i^{\text{th}}$ standard basis vector.
\begin{observation}[Exchangeability]\label{obs:exchange}
    Fix a polymatroid $P\in \R_{\ge 0}^n$ and consider bases $\mbf{x},\mbf{y}\in\calB(P)$ with $\mbf{x}(A) > \mbf{y}(A)$ on some subset $A\subseteq [n]$.
    Then there are $i\in A$, $j\notin A$, and $\wb{\vareps} \in \R_{>0}$ such that:
    \[
        \forall\vareps\in[0, \wb{\vareps}],\quad\quad \mbf{x} + \vareps (- \chi_i + \chi_j) \in \calB(P)
    \]
\end{observation}

\begin{proof}{Proof of \Cref{obs:exchange}.}
    We use $A^{c}\define [n]\setminus A$ to denote the complement of $A$.
    Let $r$ be the rank function of the polymatroid $P$.
    For every $j\in A^c$, define $B_j$ be the intersection of all tight sets containing $j$:
    \[
        B_j \define \bigcap_{B\ni j: \,\mbf{x}(B) = r(B)} B
    \]
    By \Cref{obs:tight_sets}, the set $B_j$ is also tight, meaning $\mbf{x}(B_j) = r(B_j)$.
    
    For contradiction, we assume there is no $j\in A^c$ admitting $i\in A\cap B_j$ with $\mbf{x}(i) > 0$.
    Let $B\define \bigcup_{j\in A^c} B_j$, and notice that $B$ is tight by closure under unions.
    Then $A^c \subseteq B$ and every $i\in A\cap B_j$ has $\mbf{x}(i) = 0$.
    This gives $\mbf{x}(B) = \mbf{x}(A^c)$.
    Since $\mbf{x}, \mbf{y}$ are bases with equal loads $\mbf{x}([n]) = \mbf{y}([n])$ and $\mbf{x}(A) > \mbf{y}(A)$, we have $\mbf{x}(A^c) < \mbf{y}(A^c)$.
    The non-negativity of bases completes the contradiction:
    \[
        \mbf{y}(B) \ge \mbf{y}(A^c) > \mbf{x}(A^c) = \mbf{x}(B) = r(B)
    \]
    By the contradiction, there is an $i\in A$ and $j\in A^c$ with $i\in B_j$ and $\mbf{x}(i) > 0$.
    We allow an exchange from element $i$ to $j$.
    Define the constant $\wb{\vareps}$ to be the minimum of $\mbf{x}(i)$ and the least slack on a rank function constraint that is not tight:
    \[
        \wb{\vareps} \define \min\left(\substack{\mbf{x}(i) \\ \min\{r(C) - \mbf{x}(C): r(C) - \mbf{x}(C) > 0\}}\right)
    \]
    This constant is positive since $\mbf{x}(i) > 0$ and the minimum is positive by definition.
    We claim that the following exchange property holds for any $\varepsilon\in [0, \wb{\varepsilon}]$.
    \[
        \mbf{z}_{\varepsilon} \define \mbf{x} + \varepsilon (-\chi_i + \chi_j) \in \calB(P)   
    \]
    By definition $\mbf{z}_{\varepsilon} \in \R_{\ge 0}^n$ is non-negative with $\mbf{z}_{\varepsilon}([n]) = \mbf{x}([n]) = r([n])$.
    This leaves verification of the constraint $\mbf{z}_{\varepsilon}(C) \le r(C)$ for all subsets $C\subseteq[n]$.
    These constraints may only be violated when $j\in C$ with $i\notin C$ and $\mbf{x}(C) = r(C)$.
    By our choice of $i$, every tight set $C$ with $\mbf{x}(C) = r(C)$ including $j$ must also include $i$, since $C\supseteq B_j\ni i$.
    This completes the exchange argument.
    \halmos
\end{proof}

\subsubsection{Examples of Polymatroids}\label{app:subsubsec:additional_prelim:polymatroids:examples}
We present the examples of polymatroid constraints provided in \Cref{sec:intro}.
In these examples, we describe the allocation constraints associated with a single request and note that the resource allocation game involves a sequence of the described constraints on $n$ agents arriving online. 
These examples are supplied from \citet{fujishige2005submodular}.

\begin{example}[Restricted Resource Allocation]
    The scaled simplex $\Delta(C, q)$, which models restricted resource allocation, is the base polytope of the polymatroid $R$ with the rank function:
    \[
        r(A)\define q\cdot \1{A \cap C \neq \emptyset}
    \]
\end{example}

\begin{example}[Batched and Restricted Resource Allocation]
    Let $k\in \N$ be the number of resources in the batch.
    Each resource $j\in [k]$ has a set of compatible agents $C_j\subseteq [n]$ and a quantity $q_j$.
    The quantity of each resource is divided among compatible agents.
    Specifically, for each resource $j$, we simultaneously design an allocation $\mbf{x}_j\in \R_{\ge 0}^n$ where $\mbf{x}_j(i)$ is the quantity of resource $j$ allocated to agent $i$.
    Each resource in the batch is constrained as in the restricted resource allocation setting:
    \[
        \mbf{x}_j \in\Delta(C_j, q_j),
        \quad\forall j\in [k]
    \]
    A feasible allocation vector in the batched setting encodes the total quantity assigned to each agent:
    \[
        \mbf{x} \define \sum_{j\in [k]} \mbf{x}_j
    \]
    The set of such feasible allocations is the Minkowski sum  $\Delta(C_1, q_1) + \dots + \Delta(C_k, q_k)$, and this set is a polymatroid base polytope by \Cref{obs:minkowski_closure} with rank function:
    \[
        r(A) \define \sum_{j\in [k]} q_j \cdot \1{A\cap C_j \neq \emptyset}
    \]
\end{example}

\begin{example}[Humanitarian Aid Distribution]
    We model humanitarian aid distribution on a multi-source multi-sink flow network $G = (V, E)$.
    There is a set of source nodes $S$ representing aid suppliers and a set of sink nodes $T$ with $|T| = n$ that represent service centers (agents).
    Each source $s\in S$ has a limited inventory of humanitarian aid represented by quantity $q_s \in \R_{> 0}$.
    Internal nodes $v\in V\setminus (S\cup T)$ correspond to shipping centers.
    Each directed edge $(u, v)$ represents a shipping route from node $u$ to $v$, and it has capacity $c(u,v)$.

    We are tasked with designing a flow on the network, which represents a shipping plan.
    A flow is an assignment $\varphi(e)\in \R_{\ge 0}$ to edges $e\in E$ that encodes the amount of humanitarian aid shipped along edge $(u,v)$.
    The flow must respect supplier inventories (\Cref{eq:human_aid:1}), shipping route capacities (\Cref{eq:human_aid:2}), and requires that the aid imported by a distributor equals its exports (\Cref{eq:human_aid:3}):
    \begin{align}
        &q_s \ge \sum_{(s,v)\in E} \varphi(s,v),
        &\forall s\in S \label{eq:human_aid:1}\\
        &\varphi(u, v) \le c(u, v),
        &\forall (u,v)\in E \label{eq:human_aid:2}\\
        &\sum_{(u,v)\in E} \varphi(u, v) = \sum_{(v,w)\in E} \varphi(v, w),
        &\forall v\in V\setminus (S\cup T) \label{eq:human_aid:3}
    \end{align}
    The amount of humanitarian aid received by a distribution center is the flow into its corresponding sink.
    The allocation vector $\mbf{x}$, where $\mbf{x}(t)$ is the amount of aid received by distribution center $t\in T$ is defined as:
    \[
        \mbf{x}(t) \define \sum_{(v, t)\in E} \varphi(v, t),
        \quad\forall t\in T
    \]
    We restrict to maximum flows $\varphi$ so that $\mbf{x}$ is maximal.
    \citet{fujishige2005submodular} shows that such $\mbf{x}$ form the bases of a polymatroid whose rank function is related to cuts in the flow network.
\end{example}

%% file: appendix/additional_prelim/generalized_setting.tex
\subsection{Dynamic Resource Allocation with Polymatroidal Requests}\label{app:subsec:additional_prelim:setting}
In the full generalization of our setting, the adversary designs a sequence of requests $\calR = (R_1,\dots, R_m)$, where each request is a polymatroid base polytope $R_t = \calB(P_t)$ for some polymatroid $P_t$ with rank function $r_t$.
The requests arrive one at a time, and when $R_t$ arrives, the algorithm designer is given value oracle access to the rank function $r_t$ and must irrevocably select an allocation $\mbf{x}_t\in R_t$.
All else in the allocation game remains the same.

%% file: appendix/additional_prelim/waterfill.tex
\subsection{Generalized \waterfill}\label{app:subsec:additional_prelim:wf}
We present a generalization of the \waterfill algorithm that can be applied when requests are polymatroid base polytopes.
We prove that this algorithm can be implemented efficiently.
Finally, we show that this algorithm is equivalent to the one described in \Cref{subsubsec:intro:preorded_game:Wf} in the special case when requests are restricted to scaled simplices.

\begin{definition}[Generalized \waterfill]\label{def:gen_wf}
    The (deterministic) \waterfill algorithm proceeds as follows on request sequence $\calR = (R_t)_{t\in [m]}$. 
    After producing allocations $\mbf{x}_1,\dots, \mbf{x}_{t-1}$ on the first $t-1$ requests to yield intermediate load vector $\bell_{t-1}\define \sum_{s=1}^{t-1}\mbf{x}_s$, on the arrival of the $t^{\text{th}}$ request, the \waterfill algorithm selects the feasible allocation $\mbf{x}_t$ yielding a least majorized intermediate load vector $\bell_{t}$.
    Formally, it selects $\mbf{x}_t\in R_t$ satisfying:
    \[
        \bell_{t-1} + \mbf{x}_t \preceq \bell_{t-1} + \mbf{y},
        \quad\forall \mbf{y}\in R_t
    \]
\end{definition}

We now prove that the \waterfill algorithm can be implemented efficiently.

\begin{observation}[Generalized Water-Filling Implementation]\label{obs:gen_wf_implement}
    Given access to the rank functions associated with each request, the Generalized \waterfill algorithm (\Cref{def:gen_wf}) is well defined and can be implemented efficiently.
\end{observation}

\begin{proof}{Proof of \Cref{obs:gen_wf_implement}.}
    We show that there is an allocation $\mbf{x}_t\in R_t$ that yields a least majorized intermediate load vector and that this allocation can be computed efficiently.
    Consider the set of intermediate load vectors that could be produced, $\{\bell_{t-1}\} + R_t$.
    We argue that this set is the base polytope of a polymatroid and thus admits a least majorized element by \Cref{obs:polymatroid_least_maj}.
    Notice that $\{\bell_{t-1}\}$ is the base polytope of the polymatroid with the rank function $\wh{r}(A) = \bell_{t-1}(A)$.
    Since polymatroid base polytopes are closed under Minkowski sums, the set $\{\bell_{t-1}\} + R_t$ is the base polytope of the polymatroid with rank function:
    \[
        \pi(A) = \wh{r}(A) + r_t(A) = \bell_{t-1}(A) + r_t(A)
    \]
    Let $\bell_t$ be the least majorized element of $\{\bell_{t-1}\} + R_t$ and define the allocation $\mbf{x}_t \define \bell_t - \bell_{t-1}$.
    This satisfies the \waterfill property.
    Further, we can efficiently compute $\bell_t$ and $\mbf{x}_t$ as we can implement a value oracle for the rank function $\pi$ using the vector $\bell_{t-1}$ and value oracle access to $r_t$
    \halmos
\end{proof}

Lastly, we show that the proposed general \waterfill algorithm implements the \waterfill algorithm when each request is a scaled simplex (\Cref{def:wf}).

\begin{observation}[Generalized Water-Filling on Scaled Simplices]\label{obs:gen_wf_scaled_simplex}
    For any request sequence $\calR = (R_1,\dots, R_m)$ in which each request is a scaled simplex, the Generalized \waterfill algorithm (\Cref{def:gen_wf}) and \waterfill (\Cref{def:wf}) output the same final load vector.
\end{observation}

\begin{proof}{Proof of \Cref{obs:gen_wf_scaled_simplex}.}
    Fix current loads $\bell_{t-1}$ and a request $R_t = \Delta(C_t,q_t)$. Let $\mbf{x}_t$ be the generalized \waterfill allocation and set
    \[
        h \define \min_{j\in C_t}\bigl(\bell_{t-1}(j)+\mbf{x}_{t}(j)\bigr).
    \]
    If an agent $i\in C_t$ with $\mbf{x}_t(i)>0$ has load $\bell_{t-1}(i) + \mbf{x}_t(i)$ strictly greater than $h$, transferring a sufficiently small amount of its allocation to a compatible agent with less load is a feasible Robin Hood Transfer.
    It yields a strictly less majorized load vector.
    This contradicts the choice of $\mbf{x}_{t}$. Hence, all $i\in C_t$ satisfy:
    \[
        \mbf{x}_{t}(i)=\pp{h-\bell_{t-1}(i)}.
    \]
    Any feasible allocation $\mbf{y}\in R_t$ whose minimum compatible load is at least $h$ satisfies $\mbf{y}(i)\ge \pp{h-\bell_{t-1}(i)}=\mbf{x}_{t}(i)$ for every $i\in C_t$.
    Since both allocations $\mbf{x}_t$ and $\mbf{y}$ sum to $q_t$ and allocate nothing to agents outside of $C_t$, we have $\mbf{y}=\mbf{x}_{t}$.
    Thus, $\mbf{x}_{t}$ uniquely maximizes the minimum compatible load, and the proposed generalization of \waterfill implements \waterfill on scaled simplex constraints.
    \halmos
\end{proof}

%% file: appendix/additional_prelim/payoffs.tex
\subsection{\mmo-Consistent Payoffs}\label{app:additional_prelim:payoffs}
In this section, we provide sufficient conditions for constructing \mmo-consistent payoffs (\Cref{def:mmo_cons_payoff}) and identifying when they are additionally concave (\Cref{def:conc_payoff}), so that \Cref{cor:rand_minimax_opt} guarantees the minimax optimality of water-filling against randomized algorithms.
Throughout, we allow payoffs to take values in $\R \cup \{-\infty\}$ with the convention $0 \cdot (-\infty) \define 0$.
We then catalog concrete payoffs spanning maximization objectives and minimization objectives.

Every \mmo-consistent payoff that depends only on the realized load vector and hindsight optimum can be written as $\phi(\alg, \calR) = \Psi(\alg(\calR), \opt(\calR))$.
Our first observation shows that concavity on each scaled simplex $\Delta([n], q)$ simultaneously yields both \mmo-consistency and payoff concavity.
\begin{observation}[Simplex-Concavity Criterion]\label{obs:simplex_concave_payoff}
    Let $\Psi : \bigcup_{q \ge 0} \left(\Delta([n], q) \times \Delta([n], q)\right) \to \R \cup \{-\infty\}$ be symmetric in its second argument, and define the payoff
    \[
        \phi(\alg, \calR) \define \Psi\left(\alg(\calR), \opt(\calR)\right)
    \]
    Consider the map $\mbf{x} \mapsto \Psi(\mbf{x}, \bell^*)$ on $\Delta([n], q)$ for every $q \ge 0$ and $\bell^* \in \Delta([n], q)$.
    \begin{enumerate}
        \item If each such map is Schur-concave, then $\phi$ is \mmo-consistent.
        \item If each such map is symmetric and concave, then $\phi$ is both \mmo-consistent and concave.
    \end{enumerate}
\end{observation}

\begin{proof}{Proof of \Cref{obs:simplex_concave_payoff}.}
    For the first claim, suppose $(\alg, \calR) \unlhd (\wb{\alg}, \wb{\calR})$.
    Then $\opt(\calR) \sim \opt(\wb{\calR})$ and $\alg(\calR) \preceq \wb{\alg}(\wb{\calR})$.
    This implies that each vector $\alg(\calR), \wb{\alg}(\wb{\calR}), \opt(\calR), \opt(\wb{\calR})$ lies in the scaled simplex $\Delta([n], q)$, where $q \define \opt(\calR)([n])$.
    Schur-concavity in the first argument and symmetry in the second give:
    \begin{align*}
        \phi(\alg, \calR)
        &= \Psi(\alg(\calR), \opt(\calR)) \\
        &\ge \Psi(\wb{\alg}(\wb{\calR}), \opt(\calR)) \\
        &= \Psi(\wb{\alg}(\wb{\calR}), \opt(\wb{\calR})) \\
        &= \phi(\wb{\alg}, \wb{\calR})
    \end{align*}
    This establishes \mmo-consistency.

    For the second claim, fix any $\bell^* \in \R_{\ge 0}^n$ with $q \define \bell^*([n])$.
    Symmetry and concavity of $\mbf{x} \mapsto \Psi(\mbf{x}, \bell^*)$ on $\Delta([n], q)$ imply Schur-concavity on $\Delta([n], q)$ \citep{arnold1987majorization,marshall2011majorization}.
    Hence $\phi$ is \mmo-consistent by the first claim.
    To verify payoff concavity, recall that any randomized algorithm $\wb{\alg}$ and its deterministic equivalent $\E\wb{\alg}$ satisfy the following on any request sequence $\calR$:
    \[
        \E\left[\wb{\alg}(\calR)\right]
        = (\E\wb{\alg})(\calR)
    \]
    Let $q \define \opt(\calR)([n])$ be the total quantity arriving over $\calR$.
    Because every feasible allocation in each request distributes the same total quantity, the random final load vector $\wb{\alg}(\calR)$ lies almost surely in $\Delta([n], q)$.
    Applying Jensen's inequality to the concave function $\mbf{x} \mapsto \Psi(\mbf{x}, \opt(\calR))$ on $\Delta([n], q)$ gives:
    \begin{align*}
        \E\left[\phi(\wb{\alg}, \calR)\right]
        &= \E\left[\Psi(\wb{\alg}(\calR), \opt(\calR))\right] \\
        &\le \Psi\left(\E[\wb{\alg}(\calR)], \opt(\calR)\right) \\
        &= \phi(\E\wb{\alg}, \calR)
    \end{align*}
    Thus, $\phi$ is concave.
    \halmos
\end{proof}

Requiring concavity on each scaled simplex $\Delta([n], q)$, as opposed to globally on $\R_{\ge 0}^n$, is essential for scale-invariant objectives.
For example, $\alpha$-Tsallis entropy is concave on every $\Delta([n], q)$ and hence satisfies the hypotheses of \Cref{cor:minimax_comp_ratio}, even though it is not concave on $\R_{\ge 0}^n$.
Similarly, the Gini index is convex on every $\Delta([n], q)$ for $q > 0$, even though it is not convex on $\R_{\ge 0}^n$.

The classes of \mmo-consistent payoffs and concave \mmo-consistent payoffs also enjoy convenient closure properties.
\begin{observation}[Closure Properties]\label{obs:payoff_closure}
    Let $\{\phi_j\}_{j \in \calJ}$ be a finite family of \mmo-consistent payoffs.
    Then each of the following payoffs is also \mmo-consistent:
    \begin{enumerate}
        \item \emph{Non-negative linear combinations and shifts:} $\phi(\alg, \calR) \define \sum_{j \in \calJ} w_j \phi_j(\alg, \calR) + c(\opt(\calR))$ for any weights $w_j \in \R_{\ge 0}$ and symmetric function $c : \R_{\ge 0}^n \to \R$.
        \item \emph{Pointwise minima:} $\phi(\alg, \calR) \define \min_{j \in \calJ} \phi_j(\alg, \calR)$.
        \item \emph{Composition:} $h \circ \phi_j$ for any real-valued $\phi_j$ and any non-decreasing function $h : I \to \R \cup \{-\infty\}$ defined on an interval $I \subseteq \R$ containing the range of $\phi_j$.
    \end{enumerate}
    Moreover, if every $\phi_j$ is concave, then the resulting payoff is also concave, provided $h$ is concave in item~3.
\end{observation}

\begin{proof}{Proof of \Cref{obs:payoff_closure}.}
    Preservation of \mmo-consistency under all three operations follows immediately from \Cref{def:mmo_cons_payoff}.
    For concavity, fix a randomized algorithm $\wb{\alg}$ and request sequence $\calR$.
    Item~1 follows from linearity of expectation.
    For item~2, each $j \in \calJ$ satisfies:
    \[
        \E\left[\min_{k \in \calJ} \phi_k(\wb{\alg}, \calR)\right]
        \le \E\left[\phi_j(\wb{\alg}, \calR)\right]
        \le \phi_j(\E\wb{\alg}, \calR)
    \]
    Taking the minimum over $j \in \calJ$ on the right-hand side gives the claim.
    For item~3, Jensen's inequality for the concave function $h$ on $I$ followed by monotonicity yields:
    \begin{align*}
        \E\left[h(\phi_j(\wb{\alg}, \calR))\right]
        &\le h\left(\E[\phi_j(\wb{\alg}, \calR)]\right) \\
        &\le h\left(\phi_j(\E\wb{\alg}, \calR)\right)
    \end{align*}
    This completes the proof.
    \halmos
\end{proof}

Combining \Cref{obs:simplex_concave_payoff,obs:payoff_closure} immediately produces rich families of concave \mmo-consistent payoffs for both equity-maximizing and inequity-minimizing objectives from \Cref{app:subsec:additional_prelim:maj}.
We provide some specific examples below.

\begin{observation}[Maximization Payoffs]\label{obs:max_concave_payoffs}
    Let $f : \R_{\ge 0}^n \to \R_{\ge 0}$ be symmetric and concave on $\Delta([n], q)$ for every $q \ge 0$.
    Then each of the following payoffs is \mmo-consistent and concave:
    \begin{enumerate}
        \item \emph{Competitive ratio:} $\textsc{CR-Payoff}_f(\alg, \calR) \define f(\alg(\calR)) / f(\opt(\calR))$, taking value $1$ whenever $f(\opt(\calR)) = 0$.
        \item \emph{Negated $\alpha$-regret for $\alpha > 0$:} $f(\alg(\calR)) - \alpha \cdot f(\opt(\calR))$.
        \item \emph{Log-competitive ratio:} $\ln\left(f(\alg(\calR)) / f(\opt(\calR))\right)$, taking value $0$ whenever $f(\opt(\calR)) = 0$ and $-\infty$ whenever $f(\alg(\calR)) = 0 < f(\opt(\calR))$.
        \item \emph{Negated $p$-th power regret for $p \ge 1$:} $-\left(f(\opt(\calR)) - f(\alg(\calR))\right)^p$.
    \end{enumerate}
    Notably, negated $\alpha$-regret for $\alpha = 1$ recovers the negation of standard regret.
\end{observation}

\begin{proof}{Proof of \Cref{obs:max_concave_payoffs}.}
    Items~1 and~2 follow directly from \Cref{obs:simplex_concave_payoff} (noting that whenever $f(\opt(\calR)) = 0$, $\textsc{CR-Payoff}_f$ is identically $1$ on $\Delta([n], \opt(\calR)([n]))$ and therefore symmetric and concave).
    Since $\opt(\calR) \preceq \alg(\calR)$ and $f$ is Schur-concave, we always have $0 \le f(\alg(\calR)) \le f(\opt(\calR))$.
    In particular, $\textsc{CR-Payoff}_f$ takes values in $[0, 1]$, so item~3 follows from item~1 and item~3 of \Cref{obs:payoff_closure} via the non-decreasing concave map $h(u) \define \ln(u)$ on $[0, 1]$ (with $\ln(0) \define -\infty$).
    For item~4, the negated additive regret $\phi(\alg, \calR) \define f(\alg(\calR)) - f(\opt(\calR))$ (item~2 with $\alpha = 1$) takes values in $(-\infty, 0]$.
    Applying item~3 of \Cref{obs:payoff_closure} to $\phi$ via $h(u) \define -(-u)^p$, which is non-decreasing and concave on $(-\infty, 0]$ for $p \ge 1$, yields $-\left(f(\opt(\calR)) - f(\alg(\calR))\right)^p$ and completes the claim.
    \halmos
\end{proof}

In particular, item~1 of \Cref{obs:max_concave_payoffs} verifies that $\textsc{CR-Payoff}_f$ satisfies the assumptions stated in \Cref{cor:rand_minimax_opt} when the objective $f$ is symmetric and concave when restricted to any scaled simplex.

We can also construct \mmo-consistent and concave payoffs for minimization objectives.
\begin{observation}[Minimization Payoffs]\label{obs:min_concave_payoffs}
    Let $g : \R_{\ge 0}^n \to \R_{\ge 0}$ be symmetric and convex on $\Delta([n], q)$ for every $q \ge 0$.
    Then each of the following payoffs is \mmo-consistent and concave:
    \begin{enumerate}
        \item \emph{Negated competitive ratio:} $-g(\alg(\calR)) / g(\opt(\calR))$, taking value $-1$ when $g(\alg(\calR)) = g(\opt(\calR)) = 0$ and value $-\infty$ when $g(\alg(\calR)) > 0$ and $g(\opt(\calR)) = 0$.
        \item \emph{Negated $\alpha$-regret for $\alpha \ge 0$:} $\alpha \cdot g(\opt(\calR)) - g(\alg(\calR))$.
        \item \emph{Negated $p$-th power regret for $p \ge 1$:} $-\left(g(\alg(\calR)) - g(\opt(\calR))\right)^p$.
    \end{enumerate}
\end{observation}

\begin{proof}{Proof of \Cref{obs:min_concave_payoffs}.}
    Since $g$ is symmetric and convex on every $\Delta([n], q)$, the negated function $-g$ is symmetric and concave on every $\Delta([n], q)$.
    This immediately establishes item~2 and the $g(\opt(\calR)) > 0$ case of item~1 via \Cref{obs:simplex_concave_payoff}.
    When $g(\opt(\calR)) = 0$ with $q \define \opt(\calR)([n])$, non-negativity, symmetry, and convexity of $g$ imply that its zero set $Z_q \define \{\mbf{x} \in \Delta([n], q) \mid g(\mbf{x}) = 0\}$ is symmetric and convex; hence the map taking value $-1$ on $Z_q$ and $-\infty$ on $\Delta([n], q) \setminus Z_q$ is symmetric and concave on $\Delta([n], q)$, establishing item~1 in full via \Cref{obs:simplex_concave_payoff}.
    For item~3, Schur-convexity of $g$ and $\opt(\calR) \preceq \alg(\calR)$ imply that the negated additive regret $\phi(\alg, \calR) \define g(\opt(\calR)) - g(\alg(\calR))$ takes values in $(-\infty, 0]$.
    Applying item~3 of \Cref{obs:payoff_closure} to $\phi$ via the non-decreasing concave map $h(u) \define -(-u)^p$ on $(-\infty, 0]$ yields $-\left(g(\alg(\calR)) - g(\opt(\calR))\right)^p$ and completes the proof.
    \halmos
\end{proof}

Notice that maximizing the expected negated competitive ratio $\E[-g(\alg(\calR)) / g(\opt(\calR))]$ is equivalent to minimizing the standard competitive ratio $\E[g(\alg(\calR))] / g(\opt(\calR))$.
Moreover, additive regret (item~2) remains well-defined and concave even for inequity measures such as variance and the Gini index that take value $0$ when $\opt(\calR)$ is uniform.

%% file: appendix/deferred_proofs/start.tex
\section{Deferred Proofs}
We provide all deferred proofs from the main text.

%% file: appendix/deferred_proofs/mmo.tex
\subsection{Deferred \mmo Proofs}\label{app:subsec:deferred_proofs:mmo}
\subsubsection{Request Sequence Properties}\label{app:subsubsec:deferred_proofs:mmo:request_sequences}
We show that every request sequence $\calR$ admits a least majorized hindsight load vector $\opt(\calR)$.
\begin{observation}[Hindsight Optimal Solution]\label{obs:hindsight_opt}
    Let $\calR = (R_1, \dots, R_m)$ be an arbitrary request sequence.
    Then the collection of feasible load vectors in hindsight $\feas(\calR)$ admits a unique least majorized element $\opt(\calR)\in \feas(\calR)$.
\end{observation}

\begin{proof}{Proof of \Cref{obs:hindsight_opt}.}
    The set $\feas(\calR)$ is the Minkowski sum of all requests:
    \[
        \feas(\calR) = R_1 + \dots + R_m
    \]
    Since polymatroid base polytopes are closed under Minkowski sums and each request is a polymatroid base polytope, the set of feasible hindsight load vectors is also a polymatroid base polytope.
    This set admits a unique least majorized element by \Cref{obs:polymatroid_least_maj}.
    \halmos
\end{proof}

We establish two important properties of the family of worst-case nested request sequences.
These are that every request sequence in this family is nested, and the ostensible worst-case request sequence parameterized by $\bell^*$ admits the least majorized load vector $\opt(\calR_{\bell^*}) = \bell^*$.
\begin{proof}{Proof of \Cref{obs:worst_case_is_nested}.}
    The ostensible worst-case request sequence parameterized by $\bell^*\in \R_{\inc}^n$, is $\calR_{\bell^*} = (R_1,\dots, R_n)$ with $R_t = \Delta([t:n], \bell^*(t))$.
    Such request sequences are nested by definition since:
    \[
        [1:n]\supseteq \dots \supseteq [n:n]
        \halmos
    \]
\end{proof}

\begin{proof}{Proof of \Cref{obs:worst_case_hindsight_load}.}
    The ostensible worst-case request sequence parameterized by $\bell^*\in \R_{\inc}^n$, is $\calR_{\bell^*} = (R_1,\dots, R_n)$ with $R_t = \Delta([t:n], \bell^*(t))$.
    We argue that $\bell^*$ is the optimal solution in hindsight on this request sequence.
    The request $R_t = \Delta([t:n], \bell^*(t))$ is a polymatroid base polytope with rank function:
    \[
        r_t(A) = \bell^*(t) \cdot \1{A\cap [t:n] \neq \emptyset}
    \]
    By \Cref{obs:minkowski_closure}, the set of feasible hindsight load vectors $\feas(\calR_{\bell^*})$ is a polymatroid base polytope with rank function:
    \[
        r_{\text{hind}}(A) = \sum_{t\in [n]} \bell^*(t) \cdot \1{A\cap [t:n] \neq \emptyset}
    \]
    
    The $k\in [n]$ smallest elements of any feasible hindsight load vector $\bell\in \feas(\calR_{\bell^*})$ must satisfy:
    \[
        \bell^{\uparrow}([k]) \le \min_{S\subseteq [n]: |S| = k} r_{\text{hind}}(S)
    \]
    We argue that $\bell^*$ makes all these inequalities tight, so it is the least majorized hindsight load vector.
    Without loss, the set $S$ with cardinality $|S| = k$ that minimizes $r_{\text{hind}}(S)$ is $S = [k]$.
    This gives:
    \[
        \min_{S\subseteq [n]: |S| = k} r_{\text{hind}}(S)
        = r_{\text{hind}}([k])
        = \bell^*([k])
    \]
    This gives $\bell^*([k]) \ge \bell^\uparrow([k])$ for all $k$, and implies $\bell^*\preceq \bell$.
    Finally $\bell^*$ is feasible in the request sequence $\calR_{\bell^*}$ by assigning all $\bell^*(t)$ quantity of the $t^{\text{th}}$ request to the compatible agent $t\in [t:n]$.
    Thus, we have shown $\bell^*$ is the least majorized hindsight load vector for $\calR_{\bell^*}$.
    \halmos
\end{proof}

\subsubsection{Counterfactual Allocation Graphs}\label{app:subsubsec:deferred_proofs:mmo:counterfact_graph}
In \Cref{subsec:worst_case:counterfact_graph}, we show that counterfactual allocation graphs admit a transport plan when requests are scaled simplices.
Our proof relied on a well-known property of \waterfill (\Cref{obs:pos_alloc_implies_low_load}), which we prove now.
In the following \Cref{lem:transport_plan_existence}, we generalize \Cref{lem:transport_plan_existence_simplex} and show that counterfactual allocation graphs for requests that are general polymatroid base polytopes admit a transport plan.

\begin{proof}{Proof of \Cref{obs:pos_alloc_implies_low_load}.}
    We show that an agent receiving positive load from the \waterfill algorithm on a scaled simplex request must have the least load among compatible agents after the request is processed.
    Consider a request $R_t = \Delta(C_t, q_t)$ with compatibilities and quantity $q_t\in \R_{> 0}$ and a load vector $\bell_{t-1}\in \R_{\ge 0}^n$.
    Let $\mbf{x}_t$ be the \waterfill allocation on $\bell_{t-1}$ and $R_t$ that produces load vector $\bell_t \define \bell_{t-1} + \mbf{x}_t$.
    We show:
    \[
        \mbf{x}_t(i) > 0
        \text{ implies }
        \bell_{t}(i) = \min_{j\in C_t} \bell_t(j)
    \]
    For contradiction, assume otherwise.
    Let $i$ be the agent with $\mbf{x}_t(i) > 0$ and $\bell_t(i) > \min_{j\in C_t} \bell_t(j)$.
    Define $L \define \argmin_{j\in C_t} \bell_t(j)$ to be the set of lowest-loaded compatible agents.
    We complete the contradiction by showing that the alternative allocation $\mbf{z}$, defined below, produces greater load on the lowest-loaded compatible agents than $\mbf{x}_t$.
    Let $\chi_i$ be the $i^{\text{th}}$ standard basis vector.
    For a scalar $\vareps \in \R_{>0}$ to be specified later, define:
    \[
        \mbf{z} = \mbf{x}_t + \varepsilon\left(-\chi_i + \frac{1}{|L|}\sum_{j\in L} \chi_j\right)
    \]
    Intuitively, $\mbf{z}$ shifts load from the high-load agent $i$ to the compatible agents with the least load.
    For sufficiently small $\vareps$, the allocation $\mbf{z}$ is feasible, and it yields greater load on the lowest-loaded agents than $\mbf{x}_t$.
    \halmos
\end{proof}

\begin{lemma}\label{lem:transport_plan_existence}
    Fix a polymatroid base polytope request $R_t = \calB(P_t)$ for some polymatroid $P_t$.
    The counterfactual allocation graph $G_t = (U_t\cup V_t, E_t)$ parameterized by $\mbf{y}_t\in R_t$ admits a feasible transport plan $\lambda_t: E_t \to \R_{\ge 0}$.
\end{lemma}

\begin{proof}{Proof of \Cref{lem:transport_plan_existence}.}
    For contradiction, assume that the counterfactual allocation graph does not admit a transport plan.
    To complete the contradiction, we identify $\mbf{z}\in R_t$ with $\bell_{t-1} + \mbf{z} \prec \bell_{t-1} + \mbf{x}_t$.
    This is impossible by the definition of the \waterfill allocation $\mbf{x}_t$ described in \Cref{app:subsec:additional_prelim:wf}.
    Since $G_t$ does not admit a transport plan, Gale's Demand Theorem \ref{thm:gales_demand} implies the existence of a right node subset $V'\subseteq V$ with:
    \[
        \sum_{v\in V'} w(v) > \sum_{u\in N(V')} w(u)
    \]
    Note that $V'$ is non-empty because it has positive weight, so we can define the set of agents with lower load than $\zeta\define \max_{(j, t)\in V'} \bell_t(j)$.
    \[
        L\define \{i\in [n]\mid \bell_{t}(i) \le \zeta\}
    \]
    We establish $\mbf{y}_t(L) > \mbf{x}_t(L)$, and then use the exchangeability of polymatroids to construct $\mbf{z}$.

    We make two observations.
    First, all the right nodes $(j,t)\in V'$ satisfy $j\in L$.
    Second, all the left node neighborhood is exactly $N(V') = \{(i,t)\}_{i\in L}$.
    Using these facts, we derive the desired inequality:
    \[
        \mbf{y}_t(L)
        \ge \sum_{v\in V'} w(v)
        > \sum_{u\in N(V')} w(u)
        = \mbf{x}_t(L) 
    \]
    
    Now, we use the exchangeability of $R_t$ to construct $\mbf{z}$ from $\mbf{x}_t$.
    Since $\mbf{x}_t([n]) = \mbf{y}_t([n])$, the above equation implies $\mbf{x}_t([n]\setminus L) > \mbf{y}_t([n]\setminus L)$.
    By \Cref{obs:exchange}, there is an agent $i\notin L$, an agent $j\in L$, and a real value $\bar{\vareps}> 0$ on which $\mbf{x}_t$ can exchange load on $i$ for load on $j$.
    Define constant $\vareps \define \min(\bar{\vareps}, (\bell_t(i) - \bell_t(j))/ 2)$.
    This value is strictly positive since $i\notin L$ and $j\in L$ gives:
    \[
        \bell_t(i) > \zeta \ge \bell_t(j) 
    \]
    Consider the following alternate allocation, which is feasible in request $R_t$ by exchangeability (\Cref{obs:exchange}).
    Notably, we use $\chi_i$ to denote the $i^{\text{th}}$ standard basis vector.
    \[
        \mbf{z} \define \mbf{x}_t + \vareps(-\chi_i + \chi_j)\in R_t
    \]
    By definition, we can produce $\bell_{t-1}+\mbf{z}$ via a Robin Hood Transfer on $\bell_t = \bell_{t-1} + \mbf{x}_t$.
    \[
        \bell_{t-1} + \mbf{z}
        = \bell_t + \vareps(-\chi_i + \chi_j)
    \]
    This is a valid Robin Hood Transfer since $\bell_{t}(i) > \bell_{t}(j)$ and $\vareps \le (\bell_{t}(i) - \bell_{t}(j)) / 2$.
    We have shown $\bell_{t-1} + \mbf{z}$ is the result of a single Robin Hood transfer on $\bell_t$, thus $\bell_{t-1} + \mbf{z} \prec \bell_{t-1} + \mbf{x}_t$.
    The \waterfill algorithm would not have played the allocation $\mbf{x}_t$, and our contradiction is complete.
    \halmos
\end{proof}

\subsubsection{Water-Filling vs. Alternative Algorithms}\label{app:subsubsec:deferred_proofs:mmo:wf_vs_alt}
In this section, we provide the proof of \Cref{lem:maj_pres}.
This proof uses characterizations of majorization provided in \Cref{app:subsec:additional_prelim:maj}.

\begin{proof}{Proof of \Cref{lem:maj_pres}.}
    Recall the \waterfill allocation $\mbf{x}$ is defined on load vector $\bell$ and request $\Delta(C, q)$ with $|C| = k$ for some integer $k$.
    Further, we consider another load vector $\wb{\bell}$ with $\bell\preceq \wb{\bell}$. The allocation $\wb{\mbf{x}}$ is arbitrarily selected from $\Delta(\wb{C}, q)$, where $\wb{C}$ is the set of $k$ agents with greatest load in vector $\wb{\bell}$.
    Our goal is to show that $\mbf{x} + \bell \preceq \wb{\mbf{x}} + \wb{\bell}$.

    We define a potential function $h_{\lambda, S}:\R_{\ge 0}^n\to\R_{\ge 0}$ parameterized by a threshold $\lambda\in\R_{\ge 0}$ and a subset of agents $S\subseteq [n]$.
    \[
        h_{\lambda, S}(\mbf{v}) \define \max_{\mbf{z}\in \Delta(S, q)} \sum_{i\in [n]}\min(\lambda, \mbf{z}(i) + \mbf{v}(i))
    \]
    This potential is concave, as it is a maximization of $\mbf{z}$ from a convex set over a function concave in both $\mbf{z}$ and $\mbf{v}$. 
    Further, we can assume the $\mbf{z}$ maximizing this function yields the least majorized $\mbf{z} + \mbf{v}$.
    We define a second potential function:
    \[
        h_{\lambda}(\mbf{z}) \define \min_{S\subseteq [n] |S|=k} h_{\lambda, S}(\mbf{z})
    \]
    This potential is likewise concave, as it is a minimization over concave functions.
    Further, it is symmetric, since the function $h_{\lambda, S}$ is invariant to relabeling the coordinates of $\mbf{z}$, given that we apply the same relabeling to the elements of $S$.
    Since it is concave and symmetric, the function $h_{\lambda}$ is Schur-concave.

    Fix a constant $\lambda \in \R_{\ge 0}$.
    Toward proving our claim, we argue that $h_{\lambda}(\wb{\bell}) = h_{\lambda, \wb{C}}(\wb{\bell})$.
    We define $\mbf{w}\in \R_{\ge 0}^n$ to be the vector with $\mbf{w}(i) = \max(0, \lambda - \wb{\bell}(i))$.
    Consider the identity
    \[
        \min(\lambda, \mbf{z}(i) + \wb{\bell}(i))
        = \lambda - \mbf{w}(i) + \min(\mbf{w}(i), \mbf{z}(i))
    \]
    Using this simplification, we get:
    \begin{align}
        &h_{\lambda, S}(\wb{\bell}) \nonumber \\
        &= \max_{\mbf{z}\in \Delta(S, q)} \sum_{i\in [n]} \min\left(\lambda, \mbf{z}(i) + \wb{\bell}(i)\right) \nonumber \\
        &= \lambda n - \mbf{w}([n]) + \max_{\mbf{z}\in \Delta(S, q)} \sum_{i\in [n]} \min(\mbf{w}(i), \mbf{z}(i)) \label{eq:wf_vs_alt:1} \\
        &= \lambda n - \mbf{w}([n]) + \min\left(q, \mbf{w}(S)\right) \nonumber 
    \end{align}
    The maximum term in \Cref{eq:wf_vs_alt:1} is at most $\min(q, \mbf{w}(S))$.
    If $q \le \mbf{w}(S)$, choose a feasible $\mbf{z}$ with $\mbf{z}(i) \le \mbf{w}(i)$ for every $i\in S$. This attains the $q$ upper bound.
    Otherwise, if $q > \mbf{w}(S)$, there is a feasible $\mbf{z}(i) \ge \mbf{w}(i)$ for all $i\in S$, and this achieves the upper bound of $\mbf{w}(S)$.
    Since $\mbf{w}(i)$ is non-increasing in $\wb{\bell}(i)$, the set $\wb{C}$ of $k$ agents with largest loads in $\wb{\bell}$ minimizes $\mbf{w}(S)$ over all $|S| = k$.
    Thus, this immediately gives $h_{\lambda}(\wb{\bell}) = h_{\lambda, \wb{C}}(\wb{\bell})$.
    
    We now complete the claim.   
    We leave notes of each step below.
    \begin{align}
        \sum_{i\in [n]} \min(\lambda, \mbf{x}(i) + \bell(i))
        &= h_{\lambda, C}(\bell)
        \label{eq:maj_pres:1} \\
        &\ge h_{\lambda}(\bell)
        \label{eq:maj_pres:2} \\
        &\ge h_{\lambda}(\wb{\bell})
        \label{eq:maj_pres:3} \\
        &= h_{\lambda, \wb{C}}(\wb{\bell})
        \label{eq:maj_pres:4} \\
        &\ge \sum_{i\in [n]} \min(\lambda, \wb{\mbf{x}}(i) + \wb{\bell}(i))
        \label{eq:maj_pres:5}
    \end{align}
    \Cref{eq:maj_pres:1} holds because \waterfill allocation $\mbf{x}\in \Delta(C, q)$ yields least majorized $\mbf{x} + \mbf{\bell}$.
    \Cref{eq:maj_pres:2} holds since $h_{\lambda}(\bell)$ is minimum over $h_{\lambda, S}(\bell)$ over all $S$ with cardinality $k$, including the set $C$.
    \Cref{eq:maj_pres:3} holds because $\bell \preceq \wb{\bell}$ and $h_{\lambda}$ is Schur-concave.
    \Cref{eq:maj_pres:4} was argued in the previous paragraph.
    Finally, \Cref{eq:maj_pres:5} holds because there is a $\mbf{z}\in \Delta(\wb{C}, q)$ satisfying:
    \[
        \mbf{z} + \wb{\bell} \preceq \wb{\mbf{x}} + \wb{\bell}
    \]
    Such a $\mbf{z}$ will yield larger value for $\sum_{i\in [n]} \min(\lambda, \mbf{z}(i) + \wb{\bell}(i))$ than $\wb{\mbf{x}}$ since this objective is Schur-concave.
    Since the above inequality holds for an arbitrary threshold $\lambda \in \R_{\ge 0}$, we have shown:
    \[
        \mbf{x} + \bell \preceq \wb{\mbf{x}} + \wb{\bell}
        \halmos
    \]
\end{proof}

%% file: appendix/deferred_proofs/comp_ratios.tex
\subsection{Deferred Competitive Ratio Proofs}\label{app:subsec:deferred_proofs:comp_ratios}
We use the shorthand below for the minimax optimal competitive ratio with the maximization objective $f$:
\[
    \textsc{MM-CR}_f
    \define\sup_{\alg} \inf_{\calR} \E\left[\textsc{CR-Payoff}_f(\alg, \calR)\right]
\]
Every function we consider induces a competitive ratio payoff $\textsc{CR-Payoff}_f$ that is $\mmo$-consistent and concave; thus we can apply \Cref{cor:minimax_comp_ratio}.
Finally, we define $h_n$ to be the $n^{\text{th}}$ harmonic number:
\begin{align*}
    h_n \define \sum_{i=1}^{n} \frac{1}{i} 
\end{align*}

\begin{observation}\label{obs:comp_ratio_egal_welfare}
    Consider the resource allocation game with $n>1$ agents, where the algorithm designer may employ randomized algorithms $\alg$, and we want to maximize the Egalitarian Welfare objective:
    \[
        \textsc{Egal}(\mbf{x}) \define \min_{i\in [n]} \mbf{x}(i)
    \]
    The minimax optimal competitive ratio is:
    \[
        \textsc{MM-CR}_{\textsc{Egal}}
        = \frac{1}{n}
    \]
\end{observation}

\begin{proof}{Proof of \Cref{obs:comp_ratio_egal_welfare}.}
    Simplification using \Cref{cor:minimax_comp_ratio} proves the claim:
    \begin{align*}
         \textsc{MM-CR}_{\textsc{Egal}}
         &= \inf_{\bell^*\in\R_{\inc}^n} \frac{\min_{i\in [n]} (H\bell^*)(i)}{\min_{i\in [n]} \bell^*(i)} \\
         &= \inf_{\bell^*\in\R_{\inc}^n} \frac{\bell^*(1) / n}{\bell^*(1)} \\
         &= \frac{1}{n}
         \halmos
    \end{align*}
    If $\bell^*(1) = 0$, then the competitive ratio is $1$, so it suffices to restrict to $\bell^*\in\R_{\inc}^n$ with $\bell^*(1) > 0$.
    \halmos
\end{proof}

\begin{observation}\label{obs:comp_ratio_nsw}
    Consider the resource allocation game with $n>1$ agents, where the algorithm designer may employ randomized algorithms $\alg$, and we want to maximize the Nash Social Welfare objective:
    \[
        \textsc{NSW}(\bell^*) \define \prod_{i\in [n]} \bell^*(i)^{1/n}
    \]
    The minimax optimal competitive ratio is:
    \[
        \textsc{MM-CR}_{\textsc{NSW}}
        = (n!)^{-1/n} \approx \frac{e}{n}
    \]
\end{observation}

\begin{proof}{Proof of \Cref{obs:comp_ratio_nsw}.}
    Simplification using \Cref{cor:minimax_comp_ratio} shows:
    \[
         \textsc{MM-CR}_{\textsc{NSW}}
         = \inf_{\bell^*\in\R_{\inc}^n} \left(\prod_{i\in [n]}\frac{(H\bell^*)(i)}{\bell^*(i)}\right)^{1/n}
    \]
    If $\bell^*(1) = 0$, then the competitive ratio is $1$, so it suffices to restrict to $\bell^*\in\R_{\inc}^n$ with $\bell^*(1) > 0$.
    We first show that the above is lower bounded by $(n!)^{-1/n}$.
    For an arbitrary $\bell^*\in\R_{\inc}^n$ with $\bell^*(1) > 0$, each agent $i\in [n]$ gives:
    \[
        \frac{(H\bell^*)(i)}{\bell^*(i)}
        \ge \frac{\bell^*(i)/(n - i + 1)}{\bell^*(i)}
        = \frac{1}{n - i + 1}
    \]
    Taking the product of these lower bounds and applying the $n^{\text{th}}$ root gives the desired lower bound.

    We now provide an upper bound on the minimax optimal competitive ratio matching the given lower bound.
    Take a sequence of profiles $\bell^*\in\R_{\inc}^n$ which has $\bell^*(i) / \bell^*(i+1)\to 0$ in the limit for all $i\in [n-1]$.
    For every agent $i\in [n]$ this yields:
    \[
        \frac{(H\bell^*)(i)}{\bell^*(i)}
        = \frac{\sum_{j \le i} \bell^*(j)/(n - j + 1)}{\bell^*(i)}
        \to \frac{1}{n - i + 1}
    \]
    Taking the product of these ratios over all agents $i\in [n]$ shows that the competitive ratio converges to $(n!)^{-1/n}$.
    Finally, we get $(n!)^{-1/n}\approx e/n$, using Stirling's approximation for $n!$, to show that:
    \[
        \lim_{n\to\infty} n\cdot\left(\frac{1}{n!}\right)^{1/n} = e
        \halmos
    \]
\end{proof}

\begin{observation}\label{obs:comp_ratio_entropy}
    Consider the resource allocation game with $n>1$ agents, where the algorithm designer may employ randomized algorithms $\alg$, and we want to maximize the $\alpha$-Tsallis entropy objective parameterized by $\alpha \in \R_{\ge 0}$:
    \[
        T_{\alpha}(\mbf{x}) \define \begin{cases}
            -\frac{1}{1-\alpha}\left(1 - \sum_{i\in [n]}\mbf{p}(i)^\alpha \right) &\alpha\neq 1\\
            -\sum_{i\in [n]} \mbf{p}(i) \ln(\mbf{p}(i)) &\alpha = 1
        \end{cases}
    \]
    where $\mbf{p} = \mbf{x} / \mbf{x}([n])$ and we use the convention $T_{\alpha}(\mbf{0}) = 0$.
    Notably, the special case of $\alpha=1$ gives the Shannon Entropy objective.
    The minimax optimal competitive ratio satisfies the following bounds:
    \[
        \frac{1}{2}
        \le \textsc{MM-CR}_{T_{\alpha}}
        \le 2^{-\min(1, \alpha)}
    \]
\end{observation}

\begin{proof}{Proof of \Cref{obs:comp_ratio_entropy}.}
    \Cref{cor:minimax_comp_ratio} shows:
    \[
        \textsc{MM-CR}_{T_{\alpha}}
        = \inf_{\bell^*\in\R_{\inc}^n} \frac{T_{\alpha}(H\bell^*)}{T_{\alpha}(\bell^*)}
    \]
    Throughout, we use the standard conventions $0^0 \define 0$ and $0\ln(0) \define 0$.

    This proof has two parts.
    First, we establish the lower bound $\textsc{MM-CR}_{T_{\alpha}} \ge 1/2$ for all $\alpha \ge 0$.
    Fix an arbitrary $\bell^* \in \R_{\inc}^n$ and define the normalized vectors $\mbf{p},\mbf{q}\in \R_{\ge 0}^n$:
    \[
        \mbf{p} \define \frac{\bell^*}{\bell^*([n])}
        \text{ and }
        \mbf{q} \define H\mbf{p}
    \]
    Since every column of $H$ sums to $1$, we have $(H\bell^*)([n]) = \bell^*([n])$ and hence $\mbf{q} = H\bell^* / (H\bell^*)([n])$.
    By scale invariance of Tsallis entropy, $T_{\alpha}(\mbf{p}) = T_{\alpha}(\bell^*)$ and $T_{\alpha}(\mbf{q}) = T_{\alpha}(H\bell^*)$.
    Define the auxiliary vectors $\mbf{v}_{\mbf{p}}, \mbf{w}_{\mbf{p}} \in \R_{\ge 0}^{2n}$:
    \begin{align*}
        &\mbf{v}_{\mbf{p}} \define (\underbrace{0, \dots, 0}_{n-1}, \mbf{p}(1), \dots, \mbf{p}(n), 1) \\
        &\mbf{w}_{\mbf{p}} \define (\mbf{q}(1), \mbf{q}(1), \mbf{q}(2), \mbf{q}(2), \dots, \mbf{q}(n), \mbf{q}(n))
    \end{align*}
    Notice that both $\mbf{v}_{\mbf{p}}$ and $\mbf{w}_{\mbf{p}}$ are sorted in non-decreasing order and sum to $2$.

   We claim that $\mbf{w}_{\mbf{p}} \preceq \mbf{v}_{\mbf{p}}$.
    Since every column of $H$ sums to $1$, we have $\mbf{q}([n]) = \mbf{p}([n]) = 1$ and hence $\mbf{w}_{\mbf{p}}([2n]) = \mbf{v}_{\mbf{p}}([2n]) = 2$.
    By the threshold characterization of majorization, it suffices to show that for every $\lambda \in \R_{\ge 0}$:
    \[
        \sum_{i\in [2n]} \min(\lambda, \mbf{w}_{\mbf{p}}(i))
        \ge \sum_{i\in [2n]} \min(\lambda, \mbf{v}_{\mbf{p}}(i))
    \]
    Using the definitions of $\mbf{w}_{\mbf{p}}$ and $\mbf{v}_{\mbf{p}}$, this inequality is equivalent to:
    \[
        2 \sum_{i\in [n]} \min(\lambda, \mbf{q}(i))
        \ge \sum_{i\in [n]} \min(\lambda, \mbf{p}(i)) + \min(\lambda, 1)
    \]
    Because $\mbf{q}(i) = \sum_{j=1}^{i} \frac{\mbf{p}(j)}{n - j + 1}$ and $\mbf{p} \in \R_{\ge 0}^n$, the vector $\mbf{q}$ is non-decreasing.
    We consider two cases for the threshold $\lambda$.

    First, suppose $\lambda \ge \mbf{q}(n)$.
    Then $\min(\lambda, \mbf{q}(i)) = \mbf{q}(i)$ for all $i \in [n]$, so the left-hand side equals $2\mbf{q}([n]) = 2$.
    Meanwhile, the right-hand side is at most $\mbf{p}([n]) + 1 = 2$, establishing the inequality.

    Second, suppose $0 \le \lambda < \mbf{q}(n)$.
    Set $\mbf{q}(0) \define 0$ and $\mbf{p}([0]) \define 0$ for convenience, and choose $k \in \{0, 1, \dots, n - 1\}$ such that $\mbf{q}(k) \le \lambda \le \mbf{q}(k + 1)$.
    Since $\mbf{q}$ is non-decreasing, \Cref{obs:worst_case_wf_closed_form_alt_maj_cond} gives $\sum_{i \in [k]} \mbf{q}(i) + (n - k)\mbf{q}(k) = \sum_{i \in [n]} \min(\mbf{q}(k), \mbf{q}(i)) = \mbf{p}([k])$.
    Consequently:
    \begin{align*}
        \sum_{i\in [n]} \min(\lambda, \mbf{q}(i))
        &= \sum_{i\in [k]} \mbf{q}(i) + (n - k)\lambda \\
        &= \mbf{p}([k]) + (n - k)(\lambda - \mbf{q}(k))
    \end{align*}
    On the other hand, we use the bounds:
    \[
        \min(1, \lambda) \le \lambda
        \text{ and }
        \min(\lambda, \mbf{p}(i)) \le \begin{cases}
            \mbf{p}(i), &i\le k \\
            \lambda, &i > k
        \end{cases}
    \]
    These upper bounds yield:
    \begin{align*}
        &\sum_{i\in [n]} \min(\lambda, \mbf{p}(i)) + \min(\lambda, 1) \\
        &\le \mbf{p}([k]) + (n - k + 1)\lambda
    \end{align*}
    Comparing the two bounds and using $n - k - 1 \ge 0$ together with $\lambda \ge \mbf{q}(k)$, we obtain:
    \begin{align*}
        &2\sum_{i\in [n]} \min(\lambda, \mbf{q}(i)) - \sum_{i\in [n]} \min(\lambda, \mbf{p}(i)) - \min(\lambda, 1) \\
        &\ge \mbf{p}([k]) + (n - k - 1)\lambda - 2(n - k)\mbf{q}(k) \\
        &\ge \mbf{p}([k]) + (n - k - 1)\mbf{q}(k) - 2(n - k)\mbf{q}(k) \\
        &= \mbf{p}([k]) - (n - k + 1)\mbf{q}(k)
    \end{align*}
    Finally, since $n - j + 1 \ge n - k + 1 > 0$ for every $j \in [k]$ and $\mbf{p}$ has non-negative entries:
    \begin{align*}
        (n - k + 1)\mbf{q}(k)
        &= \sum_{j=1}^{k} \frac{n - k + 1}{n - j + 1}\mbf{p}(j) \\
        &\le \sum_{j=1}^{k} \mbf{p}(j) \\
        &= \mbf{p}([k])
    \end{align*}
    Thus the difference is non-negative for every $\lambda \in \R_{\ge 0}$, proving $\mbf{w}_{\mbf{p}} \preceq \mbf{v}_{\mbf{p}}$.

    We now use $\mbf{w}_{\mbf{p}} \preceq \mbf{v}_{\mbf{p}}$ to prove $T_{\alpha}(\mbf{q}) \ge \frac{1}{2} T_{\alpha}(\mbf{p})$ in each of three parameter regimes: $\alpha \in [0, 1)$, $\alpha = 1$, and $\alpha > 1$.
    In the first case when $\alpha \in [0, 1)$, the map $x \mapsto x^{\alpha}$ is concave on $\R_{\ge 0}$ with $0^0 = 0$, so $\mbf{x} \mapsto \sum_{i \in [2n]} \mbf{x}(i)^{\alpha}$ is symmetric and concave.
    Thus, $\mbf{w}_{\mbf{p}} \preceq \mbf{v}_{\mbf{p}}$ implies:
    \begin{align}\label{eq:comp_ratio_entropy:1}
        &\sum_{i \in [2n]} \mbf{w}_{\mbf{p}}(i)^{\alpha}
        \ge \sum_{i \in [2n]} \mbf{v}_{\mbf{p}}(i)^{\alpha} \\
        &\Rightarrow 2\sum_{i \in [n]} \mbf{q}(i)^{\alpha}
        \ge 1 + \sum_{i \in [n]} \mbf{p}(i)^{\alpha} \nonumber \\
        &\Rightarrow -\left(1 - \sum_{i \in [n]} \mbf{q}(i)^{\alpha}\right)
        \ge -\frac{1}{2}\left(1 - \sum_{i \in [n]} \mbf{p}(i)^{\alpha}\right) \nonumber \\
        &\Rightarrow T_{\alpha}(\mbf{q}) \ge \frac{1}{2} T_{\alpha}(\mbf{p}) \nonumber
    \end{align}
    The last implication follows from dividing both sides by $1 - \alpha > 0$.
    Next, consider $\alpha = 1$.
    The function $x \mapsto -x\ln(x)$ is concave on $\R_{\ge 0}$ and vanishes at $x = 0$ and $x = 1$.
    Hence $\mbf{w}_{\mbf{p}} \preceq \mbf{v}_{\mbf{p}}$ yields:
    \begin{align*}
        &-\sum_{i \in [2n]} \mbf{w}_{\mbf{p}}(i) \ln(\mbf{w}_{\mbf{p}}(i))
        \ge -\sum_{i \in [2n]} \mbf{v}_{\mbf{p}}(i) \ln(\mbf{v}_{\mbf{p}}(i)) \\
        &\Rightarrow -2\sum_{i \in [n]} \mbf{q}(i) \ln(\mbf{q}(i))
        \ge -\sum_{i \in [n]} \mbf{p}(i) \ln(\mbf{p}(i)) \\
        &\Rightarrow 2 \cdot T_1(\mbf{q}) \ge T_1(\mbf{p})
    \end{align*}
    Finally, consider $\alpha > 1$.
    In this case, $\mbf{x} \mapsto \sum_{i \in [2n]} \mbf{x}(i)^{\alpha}$ is symmetric and convex.
    The derivation is identical to \Cref{eq:comp_ratio_entropy:1}, except that every inequality before the last line is reversed; dividing by $1 - \alpha < 0$ in the final step restores $T_{\alpha}(\mbf{q}) \ge \frac{1}{2} T_{\alpha}(\mbf{p})$.
    In every regime $\alpha \ge 0$, we conclude that $\textsc{MM-CR}_{T_{\alpha}} \ge 1/2$.

    To prove the competitive ratio upper bound $\textsc{MM-CR}_{T_{\alpha}} \le 2^{-\min(1, \alpha)}$, consider $\bell^* \in \R_{\inc}^n$ parameterized by $\vareps \in (0, 1/2)$ (using $n > 1$):
    \[
        \bell^*(i) \define \begin{cases}
            0 & i < n - 1 \\
            \vareps & i = n - 1 \\
            1 - \vareps & i = n
        \end{cases}
    \]
    Direct calculation gives $\bell^*([n]) = 1$ and
    \[
        (H\bell^*)(i) = \begin{cases}
            0 & i < n - 1 \\
            \vareps / 2 & i = n - 1 \\
            1 - \vareps / 2 & i = n
        \end{cases}
    \]
    When $\alpha = 0$, both $\bell^*$ and $H\bell^*$ have support size $2$, so $T_0(H\bell^*) / T_0(\bell^*) = 1 = 2^{-\min(1, 0)}$ as claimed.
    Assume therefore that $\alpha > 0$, and define the binary $\alpha$-Tsallis entropy $g_{\alpha}(x) \define T_{\alpha}(x, 1 - x)$ on $[0, 1/2]$, so that $T_{\alpha}(H\bell^*) / T_{\alpha}(\bell^*) = g_{\alpha}(\vareps / 2) / g_{\alpha}(\vareps)$.
    Direct differentiation gives a unified formula valid for every $\alpha > 0$:
    \[
        g_{\alpha}'(x) = \alpha \int_{x}^{1 - x} t^{\alpha - 2}\, dt
    \]
    and hence
    \[
        g_{\alpha}''(x) = -\alpha \left(x^{\alpha - 2} + (1 - x)^{\alpha - 2}\right)
    \]
    Since $\lim_{x \downarrow 0} g_{\alpha}(x) = 0$ and $g_{\alpha}'(x) > 0$ on $(0, 1/2)$, L'Hôpital's rule yields:
    \[
        \lim_{\vareps \downarrow 0} \frac{T_{\alpha}(H\bell^*)}{T_{\alpha}(\bell^*)}
        = \lim_{\vareps \downarrow 0} \frac{g_{\alpha}(\vareps / 2)}{g_{\alpha}(\vareps)}
        = \frac{1}{2} \lim_{\vareps \downarrow 0} \frac{g_{\alpha}'(\vareps / 2)}{g_{\alpha}'(\vareps)}
    \]
    There are two cases, corresponding to the cases of the minimum $\min(1, \alpha)$.
    When $\alpha > 1$, we have $\lim_{x \downarrow 0} g_{\alpha}'(x) = \alpha \int_0^1 t^{\alpha - 2}\, dt = \frac{\alpha}{\alpha - 1} \in (0, \infty)$, so the right-hand limit evaluates directly to $1/2$.
    When $\alpha \in (0, 1]$, we have $\lim_{x \downarrow 0} g_{\alpha}'(x) = \alpha \int_0^1 t^{\alpha - 2}\, dt = +\infty$ and $g_{\alpha}''(x) < 0$ on $(0, 1/2)$; applying L'Hôpital's rule once more gives:
    \begin{align*}
        \frac{1}{2} \lim_{\vareps \downarrow 0} \frac{g_{\alpha}'(\vareps / 2)}{g_{\alpha}'(\vareps)}
        &= \frac{1}{4} \lim_{\vareps \downarrow 0} \frac{g_{\alpha}''(\vareps / 2)}{g_{\alpha}''(\vareps)} \\
        &= \frac{1}{4} \lim_{\vareps \downarrow 0} \frac{2^{2 - \alpha} + \vareps^{2 - \alpha}(1 - \vareps / 2)^{\alpha - 2}}{1 + \vareps^{2 - \alpha}(1 - \vareps)^{\alpha - 2}} \\
        &= \frac{1}{4} \cdot 2^{2 - \alpha} \\
        &= 2^{-\alpha}
    \end{align*}
    where the third equality uses $2 - \alpha \ge 1 > 0$.
    In every case, taking $\vareps \downarrow 0$ yields the desired bound:
    \[
        \textsc{MM-CR}_{T_{\alpha}} \le 2^{-\min(1, \alpha)}
        \halmos
    \]
\end{proof}

\begin{observation}\label{obs:comp_ratio_power_mean}
    Consider the resource allocation game with $n>1$ agents, where the algorithm designer may employ randomized algorithms $\alg$, and we want to maximize the $ p$-power-mean objective when $p\in (0,1]$:
    \[
        M_p(\mbf{x}) \define \left(\frac{1}{n}\sum_{i\in [n]} \mbf{x}(i)^{p} \right)^{1/p}
    \]
    The minimax optimal competitive ratio satisfies:
    \[
        \textsc{MM-CR}_{M_p} \ge \max\left(p, \frac{1}{n}\right)
    \]
\end{observation}

\begin{proof}{Proof of \Cref{obs:comp_ratio_power_mean}.}
    Since the objective $M_p$ is symmetric, concave, and non-decreasing, we can apply \Cref{obs:comp_ratio_lower_bound} to get a lower bound of $1/n$.
    We still need to establish a lower bound of $p$.
    When $p = 1$, every column of $H$ sums to $1$, so $M_1(H\bell^*) = M_1(\bell^*)$ for all $\bell^* \in \R_{\inc}^n$ and the competitive ratio is $1 = p$.
    Assume therefore that $p \in (0, 1)$.
    Simplification using \Cref{cor:minimax_comp_ratio} shows:
    \[
        \textsc{MM-CR}_{M_{p}}
        = \inf_{\bell^*\in\R_{\inc}^n} \left(\frac{\frac{1}{n}\sum_{i\in [n]} (H\bell^*)(i)^p}{\frac{1}{n}\sum_{i\in [n]} \bell^*(i)^p}\right)^{1/p}
    \]
    We will ignore the $1/n$ factors in our analysis because they cancel.
    Fix an arbitrary $\bell^*\in \R_{\inc}^n$ and define $\bell\define H\bell^*$ with $\bell(0) \define 0$ for convenience.
    Let $S \define \{i \in [n] \mid \bell(i) > 0\}$ be the set of non-zero elements.
    Since $\bell = H\bell^*$ is non-decreasing and non-negative with $\bell(i) \ge \frac{\bell^*(i)}{n - i + 1} \ge 0$, every $i \notin S$ satisfies $\bell(i) = \bell(i - 1) = \bell^*(i) = 0$.
    Define the numerator and denominator terms:
    \begin{align*}
        &N \define \sum_{i\in [n]} \bell(i)^p = \sum_{i\in S} \bell(i)^p \\
        &D \define \sum_{i\in [n]} \bell^*(i)^p = \sum_{i\in S} \bell^*(i)^p
    \end{align*}
    We complete the claim by relating $N$ and $D$.
    Factoring $\bell^*(i)^p = \bell(i)^{p(1-p)} \left(\bell^*(i)\bell(i)^{p-1}\right)^p$ for each $i \in S$ and applying Hölder's inequality with conjugate exponents $\frac{1}{1-p}$ and $\frac{1}{p}$, we find:
    \begin{align}\label{eq:power_mean_cr:1}
        D
        &= \sum_{i\in S} \bell(i)^{p(1-p)} \left(\bell^*(i)\bell(i)^{p-1}\right)^p \\
        &\le \left(\sum_{i\in S} \bell(i)^p \right)^{1-p} \left(\sum_{i\in S} \bell^*(i) \bell(i)^{p-1}\right)^{p}
        \nonumber \\
        &= N^{1-p} \left(\sum_{i\in S} \bell^*(i) \bell(i)^{p-1}\right)^{p}
        \nonumber
    \end{align}
    To complete the claim, we simplify the outstanding summation term.
    Direct calculation for any $i\in [n]$ gives the following:
    \begin{align}\label{eq:power_mean_cr:2}
        \bell(i) - \bell(i-1) &= \frac{\bell^*(i)}{n - i + 1} \nonumber \\
        \iff \bell^*(i) &= (n - i + 1)(\bell(i) - \bell(i-1))
    \end{align}
    Reverse telescoping the sum of $N$ with the zero term $\bell(0) = 0$ and dropping the zero terms for $i \notin S$, we get:
    \begin{align*}
        N
        &= \sum_{i\in [n]} (n - i + 1)(\bell(i)^p - \bell(i-1)^p) \\
        &= \sum_{i\in S} (n - i + 1)(\bell(i)^p - \bell(i-1)^p)
    \end{align*}
    The function $z\mapsto z^p$ is concave on $\R_{\ge 0}$ and differentiable on $\R_{> 0}$.
    Thus, its tangent line upper bound at $\bell(i) > 0$ gives the following for each $i\in S$:
    \[
        \bell(i)^p - \bell(i-1)^p \ge p \bell(i)^{p-1}(\bell(i) - \bell(i-1))
    \]
    Combining the telescoping and tangent line arguments, then applying \Cref{eq:power_mean_cr:2} gives:
    \begin{align*}
        N
        &\ge p \sum_{i\in S} (n - i + 1) \bell(i)^{p-1} (\bell(i) - \bell(i-1)) \\
        &= p \sum_{i\in S} \bell^*(i)\cdot \bell(i)^{p-1}
    \end{align*}
    Finally, combining this inequality with the Hölder bound (\Cref{eq:power_mean_cr:1}) gives:
    \begin{align*}
        D
        &\le N^{1-p}\left(\sum_{i\in S} \bell^*(i)\cdot \bell(i)^{p-1}\right)^p \\
        &\le N^{1-p}\left(p^{-1} N\right)^p \\
        &= p^{-p} N
    \end{align*}
    Rearranging to $N/D \ge p^p$ and raising both sides to the $1/p$-th power yields $(N/D)^{1/p} \ge p$, proving the $p$ lower bound.
    \halmos
\end{proof}

\begin{observation}\label{obs:comp_ratio_match}
    Consider the resource allocation game with $n>1$ agents, where the algorithm designer may employ randomized algorithms $\alg$, and we want to maximize the fractional $b$-matching objective:
    \[
        \textsc{FM}_b(\mbf{x}) \define \sum_{i\in [n]} \min(b, \mbf{x}(i))
    \]
    The minimax optimal competitive ratio satisfies:
    \[
        \textsc{MM-CR}_{\textsc{FM}_{b}}
        = M_n\define \frac{1}{n}\sum_{i\in [n]} \min(1, h_n - h_{n-i})
    \]
\end{observation}

To compute the fractional $b$-matching competitive ratio, we use several auxiliary observations which we prove later.
\begin{observation}\label{obs:match_cr_noninc}
    The matching competitive ratio sequence $M_1, M_2, M_3\dots$ is non-increasing.
\end{observation}

\begin{observation}\label{obs:harmonic_mat_maj_pres}
    Any vectors $\bell, \bell'\in \R_{\inc}^n$ with $\bell([n]) = \bell'([n])$ and $\bell \preceq \bell'$ give $H\bell \preceq H\bell'$.    
\end{observation}

Equipped with the above observations, we can identify the exact minimax optimal competitive ratio for the allocation game under the fractional matching objective.

\begin{proof}{Proof of \Cref{obs:comp_ratio_match}.}
    By \Cref{cor:minimax_comp_ratio}, the minimax competitive ratio of $\textsc{FM}_b$ is
    \[
        \textsc{MM-CR}_{\textsc{FM}_{b}}
        = \inf_{\bell^*\in\R_{\inc}^n} \frac{\textsc{FM}_b(H\bell^*)}{\textsc{FM}_b(\bell^*)}
    \]
    Since scaling $\bell^*$ by $1/b$ preserves the ratio, we assume $b = 1$ without loss of generality.
    Through three transformations that each weakly decrease the ratio, we show that the infimum is attained at the uniform load vector $\bell^* = \mbf{1}$.
    
    First, we show that it suffices to consider load vectors satisfying $\bell^*(i) \le 1$ for all $i \in [n]$.
    Given an arbitrary $\bell^* \in \R_{\inc}^n$, define the truncated vector $\bell \in \R_{\inc}^n \cap [0,1]^n$ by
    \[
        \bell(i) \define \min(1, \bell^*(i))
    \]
    By definition, $\textsc{FM}_1(\bell) = \textsc{FM}_1(\bell^*)$.
    Moreover, since $\bell \le \bell^*$ pointwise and $H$ has non-negative entries, $H\bell \le H\bell^*$ pointwise as well.
    Because $\textsc{FM}_1$ is non-decreasing in each coordinate,
    \[
        \textsc{FM}_1(H\bell) \le \textsc{FM}_1(H\bell^*)
    \]
    so $\bell$ yields a weakly smaller ratio than $\bell^*$.
    Hence, we may restrict the infimum to load vectors $\bell \in \R_{\inc}^n \cap [0,1]^n$.
    
    Next, we show that for every $\bell \in \R_{\inc}^n \cap [0,1]^n$, there is a load vector $\wh{\bell} \in \R_{\inc}^n$ of the form
    \[
        \wh{\bell} = (0, \dots, 0, \beta, 1, \dots, 1)
    \]
    with $\beta \in (0, 1]$ that yields a weakly smaller ratio.
    Choose $\wh{\bell}$ of this form with the same total load $\wh{\bell}([n]) = \bell([n])$.
    Since both vectors lie in $[0,1]^n$, we have $\textsc{FM}_1(\wh{\bell}) = \wh{\bell}([n]) = \bell([n]) = \textsc{FM}_1(\bell)$.
    Furthermore, $\bell \preceq \wh{\bell}$ by the cumulative sum definition of majorization (\Cref{def:maj}), so \Cref{obs:harmonic_mat_maj_pres} yields $H\bell \preceq H\wh{\bell}$.
    Because $\textsc{FM}_1$ is Schur-concave, majorization gives
    \[
        \textsc{FM}_1(H\wh{\bell}) \le \textsc{FM}_1(H\bell)
    \]
    confirming that $\wh{\bell}$ yields a weakly smaller ratio than $\bell$.
    
    Finally, consider $\wh{\bell} = (0, \dots, 0, \beta, 1, \dots, 1)$ with $\wh{\bell}(k) = \beta \in (0, 1]$ for some $k \in [n]$.
    If $k = n$, then $H\wh{\bell} = \wh{\bell}$ and the ratio is identically $1$, which is attained at $\beta = 1$.
    If $k < n$, the ratio as a function of $\beta \in [0, 1]$ is
    \[
        \frac{\textsc{FM}_1(H\wh{\bell})}{\textsc{FM}_1(\wh{\bell})}
        = \frac{\sum_{i = k}^{n} \min\!\left(1,\, h_{n-k} - h_{n-i} + \frac{\beta}{n-k+1}\right)}{\beta + (n - k)}
    \]
    with the convention $h_0 \define 0$.
    This ratio is the quotient of a concave function and a strictly positive affine function of $\beta$; hence it is quasi-concave on $[0, 1]$ and attains its minimum at an extreme point $\beta \in \{0, 1\}$.
    It therefore suffices to consider binary load vectors $\wb{\bell}_k \in \R_{\inc}^n$ parameterized by $k \in [n]$ of the form
    \[
        \wb{\bell}_k(i) \define \1{i \ge k}.
    \]
    Each such vector induces the ratio
    \[
        \frac{\textsc{FM}_1(H\wb{\bell}_k)}{\textsc{FM}_1(\wb{\bell}_k)}
        = M_{n - k + 1}
    \]
    Since $M_i$ is non-increasing in $i$ (by \Cref{obs:match_cr_noninc}), the ratio is minimized at $k = 1$, where $\wb{\bell}_1 = \mbf{1}$ achieves $M_n$.
    \halmos
\end{proof}

\begin{proof}{Proof of \Cref{obs:match_cr_noninc}.}
    We first check the base case $n = 1$ directly: $M_1 = 1 \ge \frac{3}{4} = M_2$.
    Now fix any $n \ge 2$.
    For each $i \in [n]$, define $A(i, n) \define h_n - h_{i-1} = \sum_{j = i}^{n} \frac{1}{j}$ (with $h_0 \define 0$).
    Since $A(i, n)$ is strictly decreasing in $i$ with $A(1, n) = h_n > 1$ and $A(n, n) = \frac{1}{n} < 1$, there is a unique smallest integer $k_n \in \{2, \dots, n\}$ such that $A(k_n, n) < 1$.
    By definition of $M_n$,
    \begin{align*}
        &n \cdot M_n \\
        &= \sum_{i = 1}^{n} \min\!\left(1, A(i, n)\right) \\
        &= (k_n - 1) + \sum_{i = k_n}^{n} A(i, n) \\
        &= (k_n - 1) + \sum_{i = k_n}^{n} \sum_{j = i}^{n} \frac{1}{j} \\
        &= (k_n - 1) + \sum_{j = k_n}^{n} \sum_{i = k_n}^{j} \frac{1}{j} \\
        &= (k_n - 1) + \sum_{j = k_n}^{n} \left(1 - \frac{k_n - 1}{j}\right) \\
        &= (k_n - 1) + (n - k_n + 1) - (k_n - 1) A(k_n, n) \\
        &= n - (k_n - 1) A(k_n, n)
    \end{align*}
    Setting $w_n \define (k_n - 1) A(k_n, n)$, we have $M_n = 1 - \frac{w_n}{n}$, and therefore
    \begin{align*}
        &M_n \ge M_{n+1} \\
        &\iff 1 - \frac{w_n}{n} \ge 1 - \frac{w_{n+1}}{n+1} \\
        &\iff (n + 1) w_n \le n \cdot w_{n+1}
    \end{align*}
    
    We next show that $k_{n+1} \in \{k_n, k_n + 1\}$.
    For every $k \in [n]$, we have $A(k, n+1) = A(k, n) + \frac{1}{n+1} > A(k, n)$, so $A(k, n+1) > 1$ for all $k < k_n$, yielding $k_{n+1} \ge k_n$.
    On the other hand, since $k_n \le n$,
    \begin{align*}
        A(k_n + 1, n+1)
        &= A(k_n, n) + \frac{1}{n+1} - \frac{1}{k_n} \\
        &< A(k_n, n) < 1
    \end{align*}
    yielding $k_{n+1} \le k_n + 1$.
    We verify $(n + 1) w_n \le n \cdot w_{n+1}$ in each of the two cases.
    
    \paragraph{Case 1: $k_{n+1} = k_n$.}
    Here $A(k_n, n+1) = A(k_n, n) + \frac{1}{n+1} < 1$, so $A(k_n, n) < \frac{n}{n+1}$.
    Since $k_n - 1 > 0$, we get:
    \begin{align*}
        n \cdot w_{n+1}
        &= n(k_n - 1)\left(A(k_n, n) + \frac{1}{n+1}\right) \\
        &= n \cdot w_n + (k_n - 1)\frac{n}{n+1} \\
        &> n \cdot w_n + (k_n - 1) A(k_n, n) \\
        &= (n + 1) w_n
    \end{align*}
    
    \paragraph{Case 2: $k_{n+1} = k_n + 1$.}
    Here $A(k_n, n+1) = A(k_n, n) + \frac{1}{n+1} \ge 1$, so $A(k_n, n) \ge \frac{n}{n+1}$.
    Since $k_n \le n$ implies $k_n - n - 1 < 0$, we get:
    \begin{align*}
        n \cdot w_{n+1}
        &= n \cdot k_n \left(A(k_n, n) + \frac{1}{n+1} - \frac{1}{k_n}\right) \\
        &= n \cdot k_n \cdot A(k_n, n) + (k_n - n - 1)\frac{n}{n+1} \\
        &\ge n \cdot k_n \cdot A(k_n, n) + (k_n - n - 1) A(k_n, n) \\
        &= (n + 1)(k_n - 1) A(k_n, n) \\
        &= (n + 1) w_n
    \end{align*}
    In both cases $(n + 1) w_n \le n \cdot w_{n+1}$, so $M_n \ge M_{n+1}$ for all $n \ge 1$.
    \halmos
\end{proof}

\begin{proof}{Proof of \Cref{obs:harmonic_mat_maj_pres}.}
    We argue that $\bell,\bell'\in \R_{\inc}^n$ with $\bell \preceq \bell'$ gives $H\bell \preceq H\bell'$.
    For convenience, define $\mbf{x} \define H\bell$ and $\mbf{y} \define H\bell'$.
    By \Cref{lem:alt_maj_cond}, it suffices to show that the following holds for all indices $k\in [n]$:
    \[
        \sum_{i\in [n]} \min(\mbf{x}^{\uparrow}(k), \mbf{x}(i))
        \ge \sum_{i\in [n]} \min(\mbf{y}^{\uparrow}(k), \mbf{y}(i))
    \]
    \Cref{obs:worst_case_wf_closed_form_alt_maj_cond} gives both of the following:
    \begin{align*}
        &\sum_{i\in [n]} \min(\mbf{x}^{\uparrow}(k), \mbf{x}(i)) = \bell([k]) \\
        &\sum_{i\in [n]} \min(\mbf{y}^{\uparrow}(k), \mbf{y}(i)) = \bell'([k])
    \end{align*}
    By the cumulative sum definition of majorization (\Cref{def:maj}), the former $\bell([k])$ is no less than the later $\bell'([k])$ for all $k\in [n]$.
    This establishes $H\bell \preceq H\bell'$.
    \halmos
\end{proof}